\documentclass[11pt]{article}

\usepackage[ruled,vlined,linesnumbered]{algorithm2e}

\makeatletter
\newcommand\footnoteref[1]{\protected@xdef\@thefnmark{\ref{#1}}\@footnotemark}
\makeatother

\usepackage{amsmath,amssymb,amsthm}
\usepackage{nicefrac}
\usepackage{parskip}
\usepackage{fullpage} 
\usepackage{enumitem}
\usepackage[usenames,dvipsnames]{xcolor}
\usepackage{graphicx}
\graphicspath{{figures/}}
\usepackage{subfig}
\usepackage{wrapfig}
\usepackage{float}
\usepackage{multirow}
\usepackage{comment}
\usepackage{soul}

\usepackage{tikz}
\usetikzlibrary{arrows.meta}
\SetKw{Continue}{continue}
\SetKw{Break}{break}
\DontPrintSemicolon

\SetCommentSty{mycommfont}

\usepackage[colorlinks,citecolor=blue,linkcolor=BrickRed]{hyperref}
\usepackage{thmtools,thm-restate}
\usepackage{cleveref} 

  \newtheorem{theorem}{Theorem}[section]
  \newtheorem{corollary}[theorem]{Corollary}
  
  \newtheorem{lemma}[theorem]{Lemma}
  
  \newtheorem{definition}[theorem]{Definition}

  \newtheorem*{claim*}{Claim}

\newcommand{\E}{\mathbb{E}}
\newcommand{\R}{\mathbb{R}}
\newcommand{\eps}{\varepsilon}

\newcommand{\poly}{\mathrm{poly}}
\newcommand{\defeq}{:=}
\newcommand{\half}{\nicefrac12}
\newcommand{\nf}{\nicefrac}
\newcommand{\vecone}{\boldsymbol{1}}
\newcommand{\veczero}{\boldsymbol{0}}

\newcommand{\OPT}{\mathrm{OPT}}

\newcommand{\algo}{\mathcal{A}}
\newcommand{\SignSweep}{\textnormal{\textsc{SignSweep}}\xspace}
\newcommand{\PermutationGreedy}{\textnormal{\textsc{PermutationGreedy}}\xspace}
\newcommand{\groundset}{X}

\newcommand{\lovasz}{{Lov\'{a}sz} }
\newcommand{\ext}{\hat{f}}

\newcommand{\arcset}{E}

\newcommand{\partit}{\mathcal{P}}
\newcommand{\partone}{A}
\newcommand{\parttwo}{B}
\newcommand{\lcpartone}{a}
\newcommand{\lcparttwo}{b}

\newcommand{\avged}[1]{\bar{{#1}}}
\newcommand{\Fhat}{\hat{F}}

\newcommand{\Hhat}{\hat{H}}
\newcommand{\decoy}{\Hhat}
\newcommand{\fhat}{\hat{f}}

\newcommand{\hhat}{\hat{h}}

\newcommand{\fndiff}{G}
\newcommand{\proj}[1]{\mathrm{Pr}_{#1}}
\renewcommand{\fam}{\mathcal{F}}
\newcommand{\vertexset}{V}

\newcommand{\projmat}{P}
\newcommand{\partitmat}{M}

\newcommand{\partSol}{S}

\newcommand{\mypara}[1]{\noindent\textbf{#1}}

\title{Non-Adaptive Submodular Function Maximization}
\author{Andrei Graur\thanks{Supported by the Swiss State Secretariat for Education, Research and Innovation (SERI) under contract number MB22.00054.}\\ EPFL 
\and Anupam Gupta\thanks{Supported in part by NSF awards CCF-2422926 and CCF-2608359.} \\ NYU 
\and Madhusudhan Reddy Pittu\thanks{Research performed in part at Carnegie Mellon University and New York University, and supported by NSF awards CCF-2422926 and CCF-2608359.} \\ Georgia Tech 
\and Ola Svensson$^*$\\ EPFL 
}
\date{\today}

\begin{document}

\maketitle
\begin{abstract}
    We consider the problem of maximizing a general (i.e., not necessarily monotone) non-negative submodular function. 
    Prior works provide 
    both randomized and deterministic algorithms for this problem that are $\nf12$-approximations in the value-oracle model. 
    However, these algorithms are highly adaptive: the sets they query depend on their previous queries. 
    
    In this work, we ask: what approximations can we achieve without any adaptivity at all? I.e., what can we do if our (randomized) algorithms may query polynomially many sets, but then they must output a single set with large (expected) value? Previous results showed a $(\nf13-\eps)$-approximation for any $\eps > 0$, but did not rule out getting $\nf12$-approximation non-adaptively, which is the best possible using polynomially many queries even if those queries are fully adaptive. 

    We make progress on both directions. We provide a randomized, polynomial-query, non-adaptive $(\sqrt{2}-1)$-approximation and a $0.4955$ hardness of approximation result. 
    Our algorithm is a natural non-adaptive variant of the classical greedy algorithm run on a permutation selected uniformly at random. 
    To obtain our hardness of approximation result, we generalize the symmetry gap framework of \cite{vondrak2013symmetry}. Our multi-layered construction is inspired by a long line of work on parallel lower bounds, starting with \cite{nemirovski1994parallel}. 
\end{abstract}

\section{Introduction}
\label{sec:intro}

A function $f : 2^{\groundset} \rightarrow \R$ defined on subsets of a
universe ${\groundset}$ with $|{\groundset}| = n$ is \emph{submodular}
if, for any subsets $S \subseteq T \subseteq {\groundset}$ and any
element $e \in {\groundset} \setminus T$, the marginal values satisfy
$f(T \cup \{e\}) - f(T) \leq f(S \cup \{e\}) - f(S)$. Submodular
functions are used to model cuts in (hyper-)graphs, set coverage
functions, rank functions of matroids, utility functions of
allocations of goods, etc.  Correspondingly, the task of optimizing a
submodular function $f$ given access to $f$ via a \textit{value
  oracle}---i.e., finding a set $S \subseteq \groundset$ that
minimizes or maximizes $f(S)$, when we can only know the function $f$
by probing it at sets of our choosing---has attracted much attention
over the last several decades.

While the problem of submodular function minimization admits
polynomial-time algorithms (e.g., via the Ellipsoid method), the
problem of maximizing a non-negative general (i.e., not necessarily
monotone) submodular function $f$ is NP-hard, even without any
constraints on the allowed sets. It does for example capture the maximum-cut
problem as a special case. 
 Starting with \cite{feige2011maximizing}, a long line
of work
\cite{gharan2011submodular,feldman2011nonmonotone,buchbinder2015tight,buchbinder2018deterministic}
on this problem has led to the development of deterministic
polynomial-query algorithms which achieve a $\half$-approximation
ratio. A matching hardness bound by \cite{feige2011maximizing} shows that
no polynomial-query algorithm can obtain an approximation ratio of
$\half + \varepsilon$ for constant $\varepsilon>0$, even using
randomization.

Most of the algorithms mentioned above, however, are highly adaptive:
they repeatedly query the value oracle on sets whose identities
are determined by previous responses. An active line of research,
motivated by applications to massive data sets and parallel
computation, has been on reducing this adaptivity. In this current
paper, our focus is on the extreme case of \emph{non-adaptive
  algorithms}, i.e., algorithms which make no adaptive queries at
all. In other words, they can make a single round of $\poly(n)$
simultaneous queries, after which they must output a set $S$ of high
value. Even this extreme case has remained elusive: prior results
leave open the possibility that a $\half$-approximation is possible
without any adaptive queries, yet the known algorithms have
approximation ratios very far from $\half$!

Indeed, the prior results are easy to summarize:
\cite{feige2011maximizing} showed that the algorithm which returns a
uniformly random subset of elements (without making any queries at
all) is already a $\nf14$-approximation. Moreover, they showed that
the ratio of $\nf14$ is tight if the set that is output is required to
be one of the sets sampled; in addition, they gave a non-adaptive
randomized $(\nf13-\eps)$-approximation algorithm for any
$\eps > 0$.  Very recently, \cite{adamczyk2026optimal} provided a
\emph{deterministic} $(\nf14 - \eps)$-approximation algorithm for
every fixed $\eps>0$. To the best of our knowledge, no
approximation factors better than $\nf13$ are known for non-adaptive
algorithms, even using randomization---nor do we know any barriers to
getting a near-optimal $\nf12$-approximation.  We ask:

\begin{quote}
  \emph{What is the best approximation guarantee achievable by
    \underline{non-adaptive} algorithms for submodular maximization?}
\end{quote}

\subsection{Our Results}

In this paper, we substantially reduce the gap between the
approximation ratio and the hardness results for non-adaptive
algorithms for general submodular function maximization.

\begin{restatable}[Positive Results]{theorem}{PosRes}
  \label{thm:positive_res}
  There exists a randomized non-adaptive algorithm for non-negative,
  non-monotone submodular maximization which achieves a
  $(\sqrt{2}-1)$-approximation while making a polynomial number of
  queries.
\end{restatable}

\begin{restatable}[Barriers to Approximation]{theorem}{NegRes}
  \label{thm:neg_res}
  The approximation ratio for any polynomial-query non-adaptive
  algorithm must be at most $0.4955$.
\end{restatable}

We find the final hardness-of-approximation result somewhat
surprising, in light of the result in \cite{li2020polynomial} which
implies that if a random set has expected value less than
$0.499 \cdot \OPT$, then we can obtain an approximation ratio strictly better than $\half$ 
in a constant number of rounds.
Therefore, there exists an algorithm that, \emph{in a constant number of
rounds}, obtains an approximation ratio \emph{strictly better than
  $\half$} when run on our family of hard instances that yield the
$0.4955$-hardness when restricted to use no adaptivity at all.

\paragraph{Optimal Approximation Ratio.} While revising this manuscript, a prompt to Astra 6.3 led to a proof that the optimal approximation ratio for randomized non-adaptive algorithms is $2 (\sqrt{39} - 6) \approx 0.489995$. We have also obtained a Lean proof of this result. The AI generated paper and the Lean formalization are avaialable here:~\cite{nonadaptive-submodular-lean}.  We leave a human digested presentation of its proof for future work.

\subsection{Overview of Approach}
\label{sec:approach}

Here, we present an overview of our approach.  We first give an
overview of our algorithm and analysis for proving
\Cref{thm:positive_res}. We then motivate and describe our
construction that yields the hardness of approximation result in
\Cref{thm:neg_res}.

\paragraph{A $(\sqrt{2}-1)$-approximation.}
Our non-adaptive $(\sqrt{2}-1)$-approximation algorithm \SignSweep is
remarkably simple: it picks a random permutation
$\pi = (e_1, \ldots, e_n)$, considers prefixes
$P_i = \{e_1, \ldots, e_i\}$, and defines $T$ to be all the elements
$e_i$ such that $f(P_{i-1} + e_i) > f(P_{i-1})$, i.e., they give a
positive marginal value over the preceding prefix. The algorithm just
returns this set $T$, which can be computed non-adaptively. This
algorithm has also appeared in \cite{iyer2013fast}, where it was shown
to be a $\nf14$-approximation. 

In order to give a better approximation guarantee, it is helpful to
relate it to a similar---but much more adaptive---\PermutationGreedy{}
algorithm, namely the greedy algorithm that \emph{runs on a random
  permutation}. Here, we again pick a uniformly random permutation
$\pi = (e_1, \ldots, e_n)$ and start with an initial solution
$\partSol = \emptyset$; at step $t$, we add the $t^{th}$ element into
our current solution if it gives positive marginal value (i.e., we set
$\partSol = \partSol \cup \{e_t\}$ precisely when
$f(\partSol \cup \{e_t\}) > f(\partSol)$). Note that this algorithm naively has 
$n$ rounds of adaptivity. 

While the greedy algorithm is known to not give any guarantees at all
when working with a worst-case ordering, starting with a random
permutation allows us to get a relatively simple analysis of a factor
of $\nf1e - o(1)$ (see \cite[Theorem~1.3]{BFNS14}, or
\Cref{apx:sec:warmup}). This proof relates future expected progress to
the value $f(P_t)$, the value of the prefix of $\pi$ of length $t$.
In particular, by submodularity, we can lower bound the expected gain
in function value at time $t$ by $\E[[g_t]_+]$, where $[g_t]_+ \defeq \max\{0, g_t\}$ and 
$g_t \defeq f(P_t) - f(P_{t-1})$, which we then show is at least
$\frac{1}{n-t+1} \big[\frac{n-t+1}{n} \OPT - \E[f(P_{t-1})]\big]$. Since the
proofs depend only on the prefixes, this analysis easily extends to
the \SignSweep algorithm as well.

To improve the approximation ratio from for both algorithms
$\nf1e \approx 0.368$ to $\sqrt{2}-1 \approx 0.414$, we combine these
ideas with some new observations about the marginal values $g_t$
encountered at time $t$.  Inserting the elements of $T$ one at a time,
an insertion at time $t$ gains at least $[g_t]_+$ by diminishing
returns, so
\begin{equation}
  \label{eqn:intro_pathwise}
  f(T) \ge f(\varnothing) + \sum_{t=1}^n (g_t)_+ \,.
\end{equation}
Similarly, removing items of $\groundset \setminus T$ from $\groundset$ one at a time yields
$f(T) \ge f(\groundset) - \sum_{t=1}^n [g_t]_-$, where $[g_t]_- \defeq \min\{0, g_t\}$. To prove the
$(\sqrt{2}-1)$-approximation ratio, we now relate our algorithms'
progress to continuous analogues of $f(P_t)$, $(g_t)_+$, and
$-(g_t)_-$ as follows.
Consider a process where each element arrives at an independent time
drawn from $\operatorname{Unif}[0,1]$, which means that the prefix
present at time $x$ contains each element independently with
probability $x$.  Define three functions of time $x$ to measure our
progress: the rates $u(x)$ and $v(x)$ at which positive and negative
marginal values arrive, and the expected prefix value $p(x)$; these
are continuous analogues of $[g_t]_+, [g_t]_-,$ and $f(P_t)$. It is 
not difficult to show that derivative $p'(x)$ of $p(x)$ satisfies $p' = u - v$ and 
\begin{gather}
  \E\bigl[\sum_t (g_t)_+\bigr] = \int_0^1 u(x)\, dx. \label{eq:5}
\end{gather}

Combining~(\ref{eqn:intro_pathwise}) and (\ref{eq:5}) means we need to
give a lower bound on $\int_0^1 u(x) dx$. To do this, we use
submodularity to relate and constrain the functions $u$, $v$, and $p$:
if $u(x)$ is small, then no single addition improves the prefix by
much, so the prefix is already nearly as valuable as its union with an
optimal set $O$; if $v(x)$ is small, single-element deletions and the
intersection with $O$ give the same conclusion.  Equivalently, at
every time step $t$, either we can gain enough ``additional progress''
through either $u(x)$ or $-v(x)$, or else most of the possible
progress has already arrived.  Formalizing this intuition to obtain
the $\sqrt{2}-1$ approximation ratio in \Cref{thm:positive_res} comes
down to defining a convex combination of
$u(x), v(x), u(x)-v(x), u(x)+v(x)$ and bounding the integral in \eqref{eq:5}; this is
a one-dimensional variational problem, which gives us the bound of
$\sqrt{2}-1$; see \Cref{sec:non-adaptive} for details. Our bound on
this variational problem is tight, so improving on $\sqrt{2}-1$ will
require properties of submodular functions beyond these constraints.

\paragraph{Hardness of Approximation.}
For the lower bound, we begin by describing the construction showing a
$(\half + \eps)$-hardness of
approximation~\cite{feige2011maximizing}.  A hard function is
constructed by randomly partitioning $\groundset$ into two sets
$\partone$ and $\parttwo$ of equal size, and defining a function
$f_{(\partone, \parttwo)}$ that is (a)~pointwise close to the cut
function $g_{(\partone, \parttwo)}$ of a complete bipartite weighted
directed graph $G_{(\partone, \parttwo)}$ with bipartition
$(\partone, \parttwo)$ and having weight $2$ on each edge, and
(b)~satisfies $f_{(\partone, \parttwo)}(S) = |S| (n-|S|)$ when $S$ is
$\delta$-balanced on $(\partone, \parttwo)$, meaning
$||S \cap \partone| - |S \cap \parttwo|| \le \delta n$.  Note that
property (b) implies that the function looks like the cut function of
a complete unweighted graph on $\delta$-balanced sets, and thus the
value returned by the query oracle hides the membership of
$\partone, \parttwo$.  To prove a $(\half + \eps)$-hardness of
approximation (for $n$ large enough), \cite{feige2011maximizing}
argues that, with high probability, no information about the
bipartition $(\partone, \parttwo)$ is leaked after $\poly(n)$
queries. This means that a deterministic algorithm querying $f_{(\partone, \parttwo)}$ cannot distinguish
between the cases where $g_{(\partone, \parttwo)}$ is the graph cut of a complete
graph with optimum value $\nf{n^2}{4}$, and where it is the graph
cut function of a bipartite weighted graph with bipartition
$(\partone, \parttwo)$ with optimum value $\nf{n^2}{2}$.

In order to construct a submodular function $f_{(\partone, \parttwo)}$
with the properties described above, they add an ``$\eps$-small''
correction term $c$ to $g_{(\partone, \parttwo)}$ satisfying that
$c(S) + g_{(\partone, \parttwo)}(S) = |S| (n-|S|)$ for all
$\delta$-balanced $S$,\footnote{$\delta$ is a function of $\eps$, independent of $n$.} and that $|c(S)| \le \eps\, \OPT$ for all
$S$. In essence, we can view the function $f_{(\partone, \parttwo)}$
as a \textit{smoothing} of the graph cut function
$g_{(\partone, \parttwo)}$, with the function $h(S) = |S| (n-|S|)$
being a \textit{decoy} function.  Follow-up work by
\cite{vondrak2013symmetry} provides general conditions for when a pair
of a smoothing and decoy function exists for a submodular function.
In particular, these conditions are related to the symmetry of a
function under a group of permutations.
Our approach for proving \Cref{thm:neg_res} builds upon the machinery
provided by this follow-up work \cite{vondrak2013symmetry}.  We aim to
construct a class of weighted directed graphs whose corresponding cut
functions admit a pair $(\hat{f}, \hat{h})$ of a smoothing and decoy
function so that (i) $\hat{f}(S) = \hat{h}(S)$ for a family of
$\poly(n)$ random sets $S$, with high probability, and (ii) the
largest value of the decoy function, namely
$\OPT(\hat{h}) \defeq \max_{S} \hat{h}(S)$, satisfies
$\OPT(\hat{h}) < 0.4955 \cdot \OPT$.

To prove a strictly-better-than-$\half$ hardness of approximation, we
build on \cite{feige2011maximizing}. Firstly, we consider
non-symmetric submodular functions, and hence directed graphs instead
of the undirected graphs in \cite{feige2011maximizing}, since a
uniformly random set has expected value at least $\nf{\OPT}2$ for symmetric
submodular functions.
Secondly, we view 
the hardness instance in \cite{feige2011maximizing} as having one
\textit{layer} of hidden information: learning one of the sets
$\partone, \parttwo$ tells us the membership of the other. To make
this harder, we want to hide information in multiple
layers, 
much like the early work of \cite{nemirovski1994parallel}, and more
recent works proving impossibility results for parallel
polynomial-query algorithms for problems such as $\ell_p$-Lipschitz
convex optimization
\cite{balkanski2018parallelization,diakonikolas2020lower,bubeck2019complexity},
submodular function minimization
\cite{balkanski2020lower,chakrabarty2023polynomial,chakrabarty2022improved},
and submodular function maximization
\cite{balkanski2018adaptive,li2020polynomial}. All these constructions
hide information in successive layers so that, with high probability,
each round of $\poly(n)$ queries reveals at most one additional layer.

Specifically, our hard functions are based on two nested layers of
information: we partition ${\groundset}$ into two equal sized parts
$\partone$ and $\parttwo$, which are themselves partitioned into two
parts $(\partone_1, \partone_2)$ and $(\parttwo_1, \parttwo_2)$
respectively.  We then construct a $4$-partite weighted directed graph
where taking a random $\alpha$ fraction of $\partone$ and a $\beta$ random fraction of $\parttwo$ has a strictly
worse value than $0.4955 \cdot \OPT$. We call the partition
$(\partone, \parttwo)$ the \textit{coarse} partition, and
$(\partone_1, \partone_2, \parttwo_1, \parttwo_2)$ the \textit{fine}
partition of ${\groundset}$.

We show that, under mild assumptions on the vertex degrees, there
exists a pair $(\hat{f}, \hat{h})$ of smoothing and decoy functions
such that, with high probability, $\hat{f}$ and $\hat{h}$ coincide on every $S$ queried and the answers $\hat{h}(S)$ only reveal the coarse partition $\partone, \parttwo$.
In particular, values of $\hat{h}$ only depend on $|S \cap \partone|$
and $|S \cap \parttwo|$, and, for every $S$ that is proportionally balanced over $\partone_1, \partone_1, \parttwo_1$ and $\parttwo_2$, $\hat{f}(S) = \hat{h}(S)$. 
Hence, since every query made by the algorithm is, with high probability, proportionally balanced over $\partone_1, \partone_1, \parttwo_1$ and $\parttwo_2$ (if the partition is drawn uniformly at random), 
the pair $(\hat{f}, \hat{h})$ ensures that no
information regarding the partition of $\partone$ and that of
$\parttwo$ is revealed after one round of queries. 
Thus, with high probability, the output set $\hat{S}$ has expected
value similar to that of the union of a random $\alpha$ fraction of
$\partone$ and a random $\beta$ fraction of $\parttwo$, where the
randomness is taken over generating the fine partition from
$(\partone, \parttwo)$. However, since
$\hat{f}$ is point-wise close to the cut function $f$, taking a random $\alpha$
fraction from $\partone$ and a random $\beta$ fraction from $\parttwo$
has approximation ratio strictly less than $0.4955$.
This argument is then made fully rigorous by generalizing the
machinery in \cite{vondrak2013symmetry}.
See \Cref{lem:smoothing} in \Cref{sec:hardness} for details.

\subsection{Additional Related Work}
\label{sec:rel_work}

\paragraph{Constant-adaptivity Algorithms for Non-monotone Submodular Maximization.}
In addition to the results of \cite{feige2011maximizing,adamczyk2026optimal} 
on non-adaptive algorithms for non-monotone submodular maximization, there has been work on showing how to obtain an approximation ratio close to $\half$ in a constant number of rounds. 
In particular, \cite{ene2018parallel,chen2019unconstrained} showed how to obtain an $(\half-\eps)$-approximation in $O(\eps^{-1} \log \eps^{-1})$ rounds. 
Additionally, \cite{li2020polynomial} showed that unless returning a random set has an approximation ratio of $\half-\eps$, $O(\eps^{-2})$ rounds suffice to obtain a $(\half+\Omega(\eps^2))$-approximation. 

\paragraph{Oblivious Algorithms for MaxDiCut.}
Another line of work that is related to the task of designing non-adaptive algorithms for non-monotone submodular maximization is that of oblivious algorithms for the MAX-DICUT problem \cite{feige2015oblivious,singer2023oblivious,hwang2024oblivious}. 
In particular, oblivious algorithms for the MAX-DICUT problem are given as input the \textit{bias} of every vertex $v$ in a directed weighted graph $G$, defined as $\frac{d^+(v) - d^-(v)}{d^+(v) + d^-(v)}$ (i.e., the difference between out-degree and in-degree divided by the sum of its out- and in-degree), and are asked to return a subset of vertices that maximize the expected value of its corresponding cut in $G$. 
This setting is related to our problem of study, as every oblivious algorithm for DICUT can be simulated as a non-adaptive algorithm for maximizing a weighted directed graph cut function.

\paragraph{Independent Work.}
The same analysis that gives the $\sqrt{2}-1$ approximation ratio appeared in the independent work of \cite{hajiaghayi2026fully}. 
Our result was obtained in August 2026, with AI assistance, as mentioned in our Statement of AI Use.

\section{Preliminaries}
\label{sec:prelims}

Throughout, $f : 2^{\groundset} \to \R$ is a submodular function on a ground set $\groundset$ with $n \defeq |\groundset| \ge 1$, accessed through a value oracle.
Let $\OPT \defeq \max_{S \subseteq \groundset} f(S)$.
Our approximation guarantees are for nonnegative $f$, but several of the bounds below hold for every submodular $f$.

\mypara{Sets and Functions.}
For $S \subseteq \groundset$ and $e \in \groundset$, we write $S + e \defeq S \cup \{e\}$ and $S - e \defeq S \setminus \{e\}$.
We write $\vecone_S \in \{0,1\}^{\groundset}$ for the indicator vector of $S$, and $\vecone[\mathcal{E}]$ for the indicator of an event $\mathcal{E}$.
For $x \in \R$, we write $x_+ \defeq \max\{x, 0\}$ and $x_- \defeq \max\{-x, 0\}$.
Both are nonnegative, and $x = x_+ - x_-$.
Throughout the paper, if $z$ is a function, we use $z'$ to refer to its derivative. 

\mypara{Marginal values and submodularity.}
For $S \subseteq \groundset$ and $e \in \groundset$, the marginal value of $e$ with respect to $S$ is $f(e \mid S) \defeq f(S + e) - f(S)$; in particular, $f(e \mid S) = 0$ for $e \in S$.
A set function $f$ is submodular if $f(A) + f(B) \ge f(A \cup B) + f(A \cap B)$ for all $A, B \subseteq \groundset$.
Equivalently, $f$ has \emph{diminishing returns}: $f(e \mid S) \ge f(e \mid S')$ whenever $S \subseteq S' \subseteq \groundset$ and $e \notin S'$. 

\mypara{Basic properties of submodular functions.}
For a set function $f$ and a set $S \subseteq \groundset$, the \emph{complement} of $f$ is $f^c(T) \defeq f(\groundset \setminus T)$, and $f$ \emph{conditioned on} $S$ is $f_S(T) \defeq f(S \cup T) - f(S)$.
We use the following standard properties; their short proofs are in \Cref{apx:sec:basic-proofs}.

\begin{lemma}[Basic properties]
\label{lem:closure}
Let $f : 2^{\groundset} \to \R$ be submodular.
\begin{enumerate}[nosep,label=\textup{(\roman*)}, leftmargin=*, widest=iii]
\item \emph{Complement:} $f^c$ is submodular.
\item \emph{Conditioning:} for every $S \subseteq \groundset$, $f_S$ is submodular and $f_S(\varnothing) = 0$.
\item \emph{Subadditivity:} if $f(\varnothing) \ge 0$, then $f(A \cup B) \le f(A) + f(B)$ for all disjoint $A, B \subseteq \groundset$; in particular, if $f(\varnothing) = 0$, then $f(T) \le \sum_{e \in T} f(\{e\})$ for every $T \subseteq \groundset$.
\end{enumerate}
\end{lemma}

\mypara{Multilinear extension.}
The multilinear extension of $f$~\cite{calinescu2007maximizing} is $F : [0,1]^{\groundset} \to \R$,
\[
F(x) \defeq \sum_{S \subseteq \groundset} f(S) \prod_{i \in S} x_i \prod_{j \notin S} (1 - x_j) \,.
\]
That is, $F(x)$ is the expected value of $f$ on a random set that contains each element $e$ independently with probability $x_e$.

\mypara{Directed graphs.}
For a weighted directed graph with edge weights $w$, we write $d_w^+(v)$ and $d_w^-(v)$ for the weighted out-degree and in-degree of a vertex $v$.

\mypara{Random subsets.}  For $A \subseteq \groundset$ and
$p \in [0,1]$, let $A(p)$ denotes a random subset of $A$ that contains
each element of $A$ with probability $p$.  The elements need not be
included independently.  For example, if $P$ is a uniformly random
$k$-element subset of $\groundset$, then $P \cap A$ is an $A(k/n)$.
The following lemma (which follows via the \lovasz extension)  is standard (see~\cite{feige2011maximizing}); for
completeness, we prove it in \Cref{apx:sec:basic-proofs}.

\begin{lemma}[Random-sampling lemma]
\label{lem:random-sampling}
For every $A \subseteq \groundset$ and $p \in [0,1]$,
\[
\E[f(A(p))] \ge (1-p)\, f(\varnothing) + p\, f(A) \,.
\]
\end{lemma}

\section{A $(\sqrt{2}-1)$-approximation Ratio for Non-adaptive Algorithms}
\label{sec:non-adaptive}

In this section, we prove our main positive result
\Cref{thm:positive_res}, showing a $\sqrt{2}-1$-approximation for
non-adaptive submodular maximization.

\subsection{The Algorithms}
\label{sec:algorithms}

We consider two related algorithms, \SignSweep{} and
\PermutationGreedy{}, which were introduced in \Cref{sec:approach}.
Both algorithms start by choosing a uniformly random permutation $\pi = (e_1, \ldots, e_n)$
of the ground set $\groundset$, with $n = |\groundset|$. They then
define the prefixes $P_0^{\pi} = \emptyset$ and
$P_t^{\pi} = \{e_1, \ldots, e_t\}$ for all $t \in [n]$.  When $\pi$ is
clear from context, we write $P_t$ instead of $P_t^{\pi}$ to reduce
notation. The first algorithm, \PermutationGreedy, is just the classical
greedy algorithm, but considering elements according to this random
permutation:

\begin{algorithm}[H]
\caption{\PermutationGreedy$(f)$}
Pick $\pi = (e_1, \ldots e_n)$ a uniformly random permutation of $\groundset$, $G_0 = \varnothing$. \;
    \lFor{$t \in [n]$}{
        $G_t =
\begin{cases}
G_{t-1} + e_t, & \text{if } f(G_{t-1} + e_t) > f(G_{t-1}), \\
G_{t-1}, & \text{otherwise}.
\end{cases}$
    }
    \Return $G \defeq G_{n}$.
\end{algorithm}

The second algorithm, \SignSweep, is perhaps even simpler: it merely
finds all the elements that have positive marginals with respect to
the prefixes, and returns the set of these elements.

\begin{algorithm}[H]
\caption{\SignSweep$(f)$}
    Pick $\pi = (e_1, \ldots e_n)$ a uniformly random permutation of $\groundset$. \;
    \Return $T = \{e_t : f(P^{\pi}_t) > f(P^{\pi}_{t-1})\}$.
\end{algorithm}

Note that each algorithm uses exactly $n$ comparisons of function values. 
The sets compared by \SignSweep{} are the prefixes of $\pi$, which are fixed before any query is answered, and thus \SignSweep{} is non-adaptive.
However, \PermutationGreedy{} is adaptive, since the set $G_{t-1}$ it queries depends on earlier answers. 
Their common guarantee is stated in \Cref{thm:signsweep}. 
In \Cref{apx:sec:warmup}, we give a warm-up analysis of \PermutationGreedy{} that yields a $(\nf1e - o(1))$-approximation; identifying where it loses motivates both \SignSweep{} and the improved analysis. 

\begin{theorem}
  \label{thm:signsweep}
  Let $f : 2^{\groundset} \to \R$ be submodular, and let $Y$ be the output of either \SignSweep{} or \PermutationGreedy. Then
  \begin{equation}
    \label{eq:main-bound}
    \E[f(Y)] \ge (\sqrt{2} - 1)\,\OPT + \frac{2 - \sqrt{2}}{2} \bigl(f(\varnothing) + f(\groundset)\bigr) \,.
  \end{equation}
  In particular, if $f$ is nonnegative, then $\E[f(Y)] \ge (\sqrt{2} - 1)\, \OPT$.
\end{theorem}

Note that \Cref{thm:signsweep} immediately implies
\Cref{thm:positive_res}: indeed, \SignSweep{} is non-adaptive and
makes $n + 1$ queries. Moreover, for nonnegative $f$, the guarantee
from~(\ref{eq:main-bound}) implies that
$\E[f(T)] \ge (\sqrt{2}-1)\, \OPT$. Henceforth, it suffices to prove
\Cref{thm:signsweep}.

To prove \Cref{thm:signsweep}, we start by presenting some folklore
facts about bounds on marginal function value changes (i.e., how the
function changes under deletions or insertions of one element) and on
expected function values at prefixes.  The proof of
\Cref{thm:signsweep} then has two steps.  First, a common bound on
function value changes at prefixes $P_t$ shows that, for every
permutation, both $f(T)$ and $f(G)$ are at least $f(\varnothing)$ plus
the sum of the positive prefix marginals (\Cref{sec:pathwise}).
Second, in \Cref{sec:expected-prefix}, we lower-bound the expectation
of this sum by reasoning about continuous analogues of marginal
function value changes.
To keep the exposition
cleaner, we 
defer some of the more routine proofs 
to \Cref{apx:sec:algorithms}.

\subsection{Folklore Facts On Marginal Bounds}
\label{sec:basic-facts}

Throughout this section, we fix an optimal set $O$ of submodular $f$
(i.e., $f(O) = \OPT$).  For any set $S \subseteq \groundset$, the total
positive gain available from single-element additions and deletions at
$S$ is
\begin{gather}
  D_f^+(S) \defeq \sum_{e \in \groundset} f(e \mid S)_+,
  \qquad
  D_f^-(S) \defeq \sum_{e \in S} f(e \mid S - e)_- = \sum_{e \in S}
  \bigl(f(S - e) - f(S)\bigr)_+ \,. \label{eq:Dfplusminus}
\end{gather}
Thus $D_f^+(S)$ is the sum of all positive marginals at $S$ (elements
of $S$ contribute $0$), and $D_f^-(S)$ is the sum of all positive
increases obtained by dropping one element of $S$.  In particular,
$D_f^+(S) = D_f^-(S) = 0$ exactly when no single addition or deletion
strictly improves $S$.  Deletions for $f$ are additions for its
complement: for $e \in S$, we have
$f^c(e \mid \groundset \setminus S) = f(S - e) - f(S)$, and hence
\begin{equation}
\label{eq:deletion-complement}
D_f^-(S) = D_{f^c}^+(\groundset \setminus S) \,.
\end{equation}

The following lemma shows why $D_f^+$ and $D_f^-$ are useful
quantities: they bound how much can be gained by moving from $S$
towards $O$.

\begin{lemma}[Bounds On Local Changes]
\label{lem:local-move}
Let $f : 2^{\groundset} \to \R$ be submodular. 
For every $S \subseteq \groundset$,
\[
f(S \cup O) \le f(S) + D_f^+(S)
\qquad \text{and} \qquad
f(S \cap O) \le f(S) + D_f^-(S) \,.
\]
\end{lemma}

The addition bound holds because the conditioned function $f_S$ is
subadditive (\Cref{lem:closure}):
$f(S \cup O) - f(S) = f_S(O) \le \sum_{e \in O} f(e \mid S) \le
D_f^+(S)$.  Using the addition bound on the complement $f^c$, along
with \eqref{eq:deletion-complement}, gives the deletion bound; see
\Cref{apx:sec:basic-proofs} for a formal proof.

The next statement bounds the expected values of a random prefix and
of its union and intersection with $O$.  Recall from
\Cref{sec:prelims} that if $P_k$ is a uniformly random $k$-element
subset of $\groundset$, then $P_k \cap A$ is an $A(k/n)$ for every
$A \subseteq \groundset$, even though its cardinality is random.

\begin{corollary}[Uniform-prefix bounds]
  \label{cor:prefix}
  Let $f : 2^{\groundset} \to \R$ be submodular, and $\pi$ be a
  permutation of $\groundset$ with $n = |\groundset|$ chosen uniformly
  at random.  Then, for every $0 \le k \le n$,
  \begin{align*}
    \E[f(P_k)] &\ge \Bigl(1 - \frac{k}{n}\Bigr) f(\varnothing) + \frac{k}{n}\, f(\groundset), \\
    \E[f(P_k \cap O)] &\ge \Bigl(1 - \frac{k}{n}\Bigr) f(\varnothing) + \frac{k}{n}\, \OPT, ~~~\text{and}\\
    \E[f(P_k \cup O)] &\ge \frac{k}{n}\, f(\groundset) + \Bigl(1 - \frac{k}{n}\Bigr) \OPT \,.
\end{align*}
\end{corollary}

The formal proof appears in
\Cref{apx:sec:basic-proofs}.

\subsection{A Common Guarantee On Prefix Changes}
\label{sec:pathwise}

Fix a permutation $\pi = (e_1, \ldots, e_n)$ and use the prefix sets
$P_t$, the \SignSweep{} output $T$, and the greedy states $G_t$
defined in \PermutationGreedy. Let
\[
g_t \defeq f(e_t \mid P_{t-1}) = f(P_t) - f(P_{t-1})
\]
be the marginal encountered at time $t$.
Since the sum telescopes, we get
\[
  f(\groundset) - f(\varnothing) = \sum_{t=1}^n g_t \,.
\]
Using $x = x_+ - x_-$ for every real $x$ gives:
\begin{equation}
  \label{eq:telescoping}
  f(\varnothing) + \sum_{t=1}^n (g_t)_+ = f(\groundset) + \sum_{t=1}^n (g_t)_- \,.
\end{equation}
This gives the equality on the RHS of the next lemma; we will use the
positive-marginal form henceforth.

\begin{lemma}[Bound On Prefix Changes]
\label{lem:shared-pathwise}
Let $f$ be submodular and $\pi$ a permutation of~$\groundset$. 
\begin{equation}
\label{eq:pathwise}
f(T),\ f(G) \ge f(\varnothing) + \sum_{t=1}^n (g_t)_+ = f(\groundset) + \sum_{t=1}^n (g_t)_- \,.
\end{equation}
\end{lemma}

\begin{proof}
  First consider $T$. Starting from $\varnothing$, insert the elements
  of $T$ in their permutation order. Just before $e_t$ is inserted,
  we have $f(e_t \mid T \cap P_{t-1}) \geq f(e_t \mid P_{t-1}) = g_t$ from submodularity.
  Since the elements $e_t \in T$ are precisely those which have $g_t >
  0$, we can sum over these indices with $g_t > 0$ gives
  \[
    f(T) \ge f(\varnothing) + \sum_{t=1}^n (g_t)_+ \,.
  \]

  For greedy, put $h_t \defeq f(e_t \mid G_{t-1})$.  Since
  $G_{t-1} \subseteq P_{t-1}$, diminishing returns gives $h_t \ge g_t$
  for every~$t$.  \PermutationGreedy accepts $e_t$ exactly when
  $h_t > 0$, and hence
  \[
    f(G) = f(\varnothing) + \sum_{t=1}^n (h_t)_+ \ge f(\varnothing) + \sum_{t=1}^n (g_t)_+ \,.
  \]
  The identity \eqref{eq:telescoping} shows that the two expressions
  on the RHS are equal.
\end{proof}

\paragraph{The outputs are comparable; the values are not.}
One simple observation is that if we run \SignSweep{} and
\PermutationGreedy{} starting from the same permutation $\pi = (e_1, \ldots e_n)$, the
outputs will satisfy $T \subseteq G$. This holds as the condition for
adding $e_t$ to $T$ is stronger than the condition for adding
$e_t$ to $G$.  Nevertheless, neither algorithm dominates the other
in expectation, as the following two examples show.  On
$\groundset = \{1, 2\}$, the directed cut
$f(S) = \vecone[2 \in S,\ 1 \notin S]$ gives
$\E[f(T)] = 1/2 < 1 = \E[f(G)]$.  Conversely, consider the nonnegative
submodular function on $\groundset = \{1, 2, 4\}$ defined as
$f(S) = \max(S) - |S|$.  Note that $1$ is always rejected and $4$
always accepted. Moreover, \SignSweep{} accepts $2$ with probability
$1/3$ and \PermutationGreedy{} accepts $2$ with probability $1/2$.  A
simple computation then gives $\E[f(T)] = 8/3 > 5/2 = \E[f(G)]$.

To prove \Cref{thm:signsweep}, it remains to lower-bound the expected
quantity $f(\varnothing) + \sum_t (g_t)_+$. This is the subject of our
next section.

\subsection{Three Bounds On Prefix Values and Changes}
\label{sec:expected-prefix}

We now bound $f(\varnothing) + \sum_{t=1}^n (g_t)_+$ from below;
combining with \Cref{lem:shared-pathwise} proves \Cref{thm:signsweep}.

\begin{lemma}[Expected positive-prefix bound]
  \label{lem:expected-positive}
  Let $\rho = \sqrt{2} - 1$. Let $\pi$ be a uniformly random
  permutation and let $g_t = f(P_t) - f(P_{t-1})$. Then,
  \begin{equation}
    \label{eq:lemma-guarantee}
    f(\varnothing) + \E\Bigl[\sum_{t=1}^n (g_t)_+\Bigr] \ge \rho\,
    \OPT + \frac{1 - \rho}{2}\, (f(\varnothing) + f(\groundset)) \,.
  \end{equation}
\end{lemma}

To analyze the expectation of $\sum_{t=1}^n
(g_t)_+$ 
we consider the following stochastic process: give every element $e$
an independent threshold $\tau_e \sim \operatorname{Unif}[0,1]$.  For
every $x \in [0,1]$, define
\[
  R_x \defeq \{e \in \groundset : \tau_e < x\} \,.
\]
Note that this stochastic process represents a random permutation:
adding elements in increasing order of their thresholds $\tau_e$
generates a random permutation $\pi$.
For $x \in [0,1]$, define
\[
  p(x) \defeq \E[f(R_x)], \qquad
  u(x) \defeq \sum_{e \in \groundset} \E\bigl[f(e \mid R_x - e)_+\bigr], \qquad
  v(x) \defeq \sum_{e \in \groundset} \E\bigl[f(e \mid R_x - e)_-\bigr] \,.
\]
We interpret $p(x)$ as the expected value of the set present at time
$x$, and $u(x), v(x)$ as the expected arrival rates of positive and
negative marginal values respectively.  The following lemma, whose
proof we defer to \Cref{apx:sec:expected-details}, makes this
interpretation precise.

\begin{lemma}
  \label{lem:cont_version_marginals}
  Let $f : 2^{\groundset} \to \R$ be submodular, $\pi$ a random
  uniform permutation of $\groundset$. Then,
  \begin{equation}
    \label{eq:uvp-identities}
    \E\Bigl[\sum_t (g_t)_+\Bigr] = \int_0^1 u(x)\, dx,
    \qquad
    \E\Bigl[\sum_t (g_t)_-\Bigr] = \int_0^1 v(x)\, dx,
    \quad\text{and}\quad
    p'(x) = u(x) - v(x) \,,
  \end{equation}
  where $p'(x)$ is the derivative of $p(x)$.
\end{lemma}

Hence, \Cref{lem:cont_version_marginals} implies that it suffices to
bound $\int_0^1 u(x)\, dx$ from below. The following lemma gives some
convenient lower bounds on $u(x)$:

\begin{lemma}
  \label{lem:three_bounds_u}
  Let $f : 2^{\groundset} \to \R$ be submodular, $a = f(\emptyset)$
  and $b = f(\groundset)$, $A = \OPT - a$, $B = \OPT - b$, and
  $z(x) \defeq p(x) - ((1-x)\, a + x\, b)$. Then, for all $x \in (0,1)$, we have
  \begin{equation}
    \label{eq:three-bounds}
    u(x) \ge A - \frac{z(x)}{1-x},
    \qquad
    u(x) \ge A - B + z'(x),
    \qquad
    u(x) \ge A + z'(x) - \frac{z(x)}{x} \,.
  \end{equation}
\end{lemma}

\begin{proof}[Proof of \Cref{lem:three_bounds_u}]
  The proof is somewhat algebraic, but the main idea is to apply
  \Cref{lem:local-move} at $S = R_x$, the sampling bounds for
  $R_x \cap O$ and $R_x \cup O$ (as in \Cref{cor:prefix}), and
  eliminate $v$ from $u - v = A - B + z'$ from
  \eqref{eq:uvp-identities}.
  
  To begin, we prove two identities for $u$ and $v$.  For $0 < x < 1$,
  \begin{gather}
    \E[D_f^+(R_x)] = \sum_{e \in \groundset} \E\Bigl[\vecone[e \notin
    R_x] \cdot f(e \mid R_x - e)_+\Bigr] = (1-x)\, u(x) \,. \label{eq:3}
  \end{gather}
  The last equality holds because the event $e \notin R_x$ has
  probability $1-x$ and is independent of $R_x - e$.  The deletion
  identity $\E[D_f^-(R_x)] = x\, v(x)$ is identical, using the event
  $e \in R_x$, which has probability $x$. Applying
  \Cref{lem:local-move} with $S = R_x$ gives
  \begin{gather}
      D_f^+(R_x) \ge f(R_x \cup O) - f(R_x), \qquad D_f^-(R_x) \ge
      f(R_x \cap O) - f(R_x) \,. \label{eq:1}
  \end{gather}
  Moreover, \Cref{lem:random-sampling} applied first to $R_x \cap O$
  under $f$ and then to $\groundset \setminus (R_x \cup O)$ under the
  complement function $f^c$, gives 
  \begin{gather}
    \E[f(R_x \cap O)] \ge (1-x)\, a + x\, \OPT, \qquad \E[f(R_x \cup
    O)] \ge x\, b + (1-x)\, \OPT \,.  \label{eq:2}
  \end{gather}
  Taking expectations in~(\ref{eq:1}), using~(\ref{eq:3}) and its
  counterpart for $v(x)$, and the definition of $p(x) = \E[f(R_x)]$
  yields
  \begin{align*}
    u(x) \ge \frac{x}{1-x}\, b + \OPT - \frac{p(x)}{1-x}, \qquad
    v(x) \ge \frac{1-x}{x}\, a + \OPT - \frac{p(x)}{x} \,.
  \end{align*}
  Because $R_x$ is an independent $x$-sample of $\groundset$,
  \Cref{lem:random-sampling} with $A = \groundset$ gives
  $p(x) \ge (1-x)\, a + x\, b$.  Thus the excess
  $z(x) = p(x) - ((1-x)\, a + x\, b)$ satisfies $z(x) \ge 0$ and
  $z(0) = z(1) = 0$, and the preceding bounds simplify to
  \begin{gather}
    u(x) \ge A - \frac{z(x)}{1-x}, \qquad v(x) \ge B - \frac{z(x)}{x}
    \,. \label{eq:4}
  \end{gather}
  Also, taking the definition of $z$, differentiating, and using
  $p'(x) = u(x) - v(x)$ from~\Cref{lem:cont_version_marginals}  gives
  \begin{gather}
    u(x) - v(x) = A - B + z'(x) \,.
  \end{gather}
  We now eliminate $v$: its lower bound (\ref{eq:4}), and its
  nonnegativity give two further lower bounds on $u$: $v \ge 0$ gives
  the drift bound $u \ge A - B + z'$, while $v \ge B - z/x$ gives the
  deletion bound $u \ge A + z' - z/x$.  Together with the addition
  bound $u \ge A - z/(1-x)$, this proves \eqref{eq:three-bounds}.
\end{proof}

We call the bounds in \eqref{eq:three-bounds} the \emph{addition},
\emph{drift}, and \emph{deletion} bounds, respectively. We may think
of $z(x)$ as the \emph{excess} of $p(x)$ over the line between its
endpoints, and this captures the essential tension of the approach:
if $u(x)$ and $v(x)$ are small in absolute value, $p(x)$ and thus the
excess $z(x)$ have to be large---i.e., the prefix must be valuable.
The constraints \eqref{eq:three-bounds}, together with $u \ge 0$,
$z \ge 0$, and $z(0) = z(1) = 0$ are now used to bound $\int u(x) dx$
in the following lemma.

\begin{restatable}[Combining the Three Bounds]{lemma}{OneD}
  \label{lem:one-dimensional}
  Let $A, B \ge 0$, let $z : [0,1] \to \R_{\ge 0}$ be absolutely
  continuous with $z(0) = z(1) = 0$, and let
  $u : [0,1] \to \R_{\ge 0}$ be integrable.  If the three inequalities
  in \eqref{eq:three-bounds} hold for $x \in (0,1)$ almost surely, then
  \begin{equation}
    \label{eq:one-dimensional}
    \int_0^1 u(x)\, dx \ge \frac{A}{\sqrt{2}} - \Bigl(1 - \frac{1}{\sqrt{2}}\Bigr) B \,.
  \end{equation}
\end{restatable}

The proof of this lemma, which we defer in
\Cref{apx:sec:one-dimensional}, uses the drift bound from
(\ref{eq:three-bounds}) on an initial interval $[0, \phi]$, the
trivial bound $u \ge 0$ on a final interval $[1 - \phi, 1]$, and a
convex combination of the addition and deletion bounds from
(\ref{eq:three-bounds}) in between. The weights of this convex
combination are chosen so that all terms involving $z$ telescope. The
optimal cutoff is $\phi = 1 - 1/\sqrt{2}$. Finally, we are ready to
prove \Cref{lem:expected-positive}.

\begin{proof}[Proof of \Cref{lem:expected-positive}]
  Applying the first identity from \eqref{eq:uvp-identities} gives
  \begin{align*}
    a + \E\Bigl[\sum_t (g_t)_+\Bigr]
    &= a + \int_0^1 u(x)\, dx 
    \ge a + \frac{A}{\sqrt{2}} - \Bigl(1 - \frac{1}{\sqrt{2}}\Bigr) B \\
    &= (\sqrt{2} - 1)\, \OPT + \frac{2 - \sqrt{2}}{2}\, (a + b),
  \end{align*}
  where the inequality was obtained by applying
  \Cref{lem:one-dimensional}; this proves \eqref{eq:lemma-guarantee}.
\end{proof}

We can now prove both algorithmic guarantees.

\begin{proof}[Proof of \Cref{thm:signsweep}]
  Let $Y$ denote either $T$ or $G$, and put $a = f(\varnothing)$ and
  $b = f(\groundset)$.  By \Cref{lem:shared-pathwise}, we obtain
  \[
    \E[f(Y)] \ge f(\varnothing) + \E\left[\sum_{t=1}^n (g_t)_+\right] \,.
  \]
  \Cref{lem:expected-positive} then yields 
  \[
    \E[f(Y)] \ge (\sqrt{2} - 1)\, \OPT + \frac{2 - \sqrt{2}}{2}\, (a + b) \,.
  \]
  For nonnegative $f$, both $a,b$ are nonnegative and thus the
  conclusion follows.
\end{proof}

We prove in \Cref{apx:sec:tightness} that the analysis in
\Cref{lem:one-dimensional} is tight, and that $\sqrt{2} - 1$ is the
best factor that follows from the constraints in
\eqref{eq:three-bounds}. This does not show that $\sqrt{2} - 1$ is
tight for either algorithm, though \Cref{thm:neg_res} shows that the worst-case ratio of
\SignSweep{} is at most $0.4955$.

\section{Hardness of Approximation for Non-adaptive Algorithms}
\label{sec:hardness}

In this section, we prove a $0.4955$ upper bound on the approximation ratio of (randomized or deterministic) non-adaptive algorithms. 
As explained in \Cref{sec:approach}, the family of hard instances that we use to prove this result are smoothings of (weighted) directed graph cut functions. 
We first describe the directed graph cut instances that determine the family of hard instances. We then generalize the machinery developed in \cite{vondrak2013symmetry} and use it to obtain a suitable smoothing. 
Finally, we prove \Cref{thm:neg_res}, which, for convenience, we restate below. 

\NegRes*

We consider $4$-partite directed graph cut instances, determined by a partition $\partit = (\partone_1, \partone_2, \parttwo_1, \parttwo_2)$ of $\groundset$. 
The sizes of these parts of $\partit$ are $|\partone_1| = |\parttwo_2| = \frac{n}{3}$, and $|\partone_2| = |\parttwo_1| = \frac{n}{6}$. 
The total weight of the edges between any ordered pair of parts is shown in \Cref{fig:partititon}. 

\begin{figure}[htp!]
    \centering
    \caption{Directed $4$-partite Graph Adversarial Instance.}
    \begin{tikzpicture}[
  x=1pt, y=1pt, font=\small,
  outline/.style={rounded corners=2pt, line width=.53pt},
  rule/.style={draw=black!58, line width=.4pt},
  cluster/.style={font=\footnotesize, text=black!85, inner sep=0pt},
  arc/.style={-{Stealth[length=4.35pt,width=3.45pt]}, line width=.52pt,
              shorten >=.75pt, shorten <=.4pt},
  wt/.style={inner sep=2.05pt}
]
  \foreach \cx/\cy/\partname/\side/\copies in {
    0/65/A_1/1/2, 104/65/B_1/1/1, 0/0/A_2/-1/1, 104/0/B_2/-1/2
  }{
    \pgfmathtruncatemacro{\halfwidth}{10*\copies}
    \begin{scope}[shift={(\cx,\cy)},yscale=\side]
      \begin{scope}
        \clip[rounded corners=2pt] (-\halfwidth,-8) rectangle (\halfwidth,21);
        \fill[black!7] (-\halfwidth,8) rectangle (\halfwidth,21);
      \end{scope}
      \draw[rule] (-\halfwidth,8) -- (\halfwidth,8);
      \ifnum\copies=2
        \draw[rule,dash pattern=on 1.8pt off 1pt] (0,8.3) -- (0,20.7);
        \foreach \dx in {-10,10} \node[cluster] at (\dx,14.5) {$m$};
      \else
        \node[cluster] at (0,14.5) {$m$};
      \fi
      \draw[outline] (-\halfwidth,-8) rectangle (\halfwidth,21);
      \node at (0,0) {$\partname$};
    \end{scope}
  }

  \foreach \cx in {0,104}{
    \begin{scope}[shift={(\cx,0)}]
      \draw[arc] (-3,8) .. controls (-10,23) and (-10,42) ..
        node[wt,left] {$9$} (-3,57);
      \draw[arc] (3,57) .. controls (10,42) and (10,23) ..
        node[wt,right] {$8$} (3,8);
    \end{scope}
  }
  
  \draw[arc] (20,62) .. controls (44,55) and (73,36) ..
    node[wt,above right] {$10$} (90,8);
  \draw[arc] (84,3) .. controls (60,10) and (31,29) ..
  node[wt,below left] {$7$} (14,57);
  \label{fig:partititon}
\end{tikzpicture}
\caption*{\small Each cell marked $m$ represents a cluster
    of $m$ vertices. Arrow labels indicate the total directed
    weight between the corresponding parts.}
\end{figure}

To compactly represent this graph cut instance, following \cite{vondrak2013symmetry}, we use the terminology of \textit{refinements} of weighted directed graphs, i.e., graphs where each vertex is replaced by a cluster of vertices of a given size $m$. 
Note that, for the partitions $\partit$ we consider, the parts $\partone_1$ and $\parttwo_2$ have sizes twice as large as $\partone_2$ and $\parttwo_1$. Hence, we represent the $4$-partite graph in \Cref{fig:partititon} as a refinement of a $6$-vertex graph with vertex set $\vertexset = \{\lcpartone_{1,1}, \lcpartone_{1,2}, \lcpartone_{2}, \lcparttwo_{1}, \lcparttwo_{2,1}, \lcparttwo_{2,2}\}$, where $\lcpartone_{1,1}, \lcpartone_{1,2}$ and $\lcparttwo_{2,1}, \lcparttwo_{2,2}$ ``represent'' $\partone_1$ and $\parttwo_2$ respectively, each vertex is replaced by a cluster of size $m = \frac{n}{6}$ and the weighted directed edges are set in a natural way (to satisfy the total weight equations given by \Cref{fig:partititon}). 
We formally define the refinement of a graph as follows. 

\begin{definition}[Graph Refinement Instance]
\label{def:graph_part_inst}
    Let $G = (\vertexset, \arcset, w)$ be a weighted directed graph and $\groundset$ a ground set with $|\groundset| = n$ with $m = n / |\vertexset| \in \mathbb{N}$. We call $G' = (\groundset, \arcset', w')$ the graph refinement instance of $G$ if \begin{enumerate}
        \item $\groundset = \sqcup_{i \in \vertexset} \groundset_i$, and $|\groundset_i| = m$ for all $i \in \vertexset$. 
        \item For every $i \in \vertexset$, there are no edges in $G'$ between vertices of $\groundset_i$
        \item For every $i, j \in \vertexset$ with $i \neq j$, $a \in \groundset_i, b \in \groundset_j$, $w'_{a, b} = \frac{w_{i, j}}{m^2}$. 
    \end{enumerate}
\end{definition}

The corresponding graph cut function of a graph refinement instance has a simple expression given by the \Cref{lem:blow_up_fcn} stated below.  
For the rest of the section, when $G'$ is a graph refinement instance of $G = (\vertexset, \arcset, w)$ and $\groundset$ is the vertex set of $G'$, we define, $\proj{G}: [0, 1]^{\groundset} \to [0, 1]^V$ as the averages of entries of $x$ across the $\groundset_i$'s, meaning 
\[
\proj{G}(x)_i \defeq \sum_{a \in \groundset_i} \frac{x_a}{|\groundset_i|}, \enspace \text{for all } i \in \vertexset \,.
\]
Additionally, for the rest of this section, for any submodular $f: 2^{\groundset} \to \R$, we sometimes overload notation and, for $x \in [0, 1]^{\groundset}$, write $f(x)$ to mean the value of the multilinear extension for $f$ at $x$. 

\begin{lemma}
\label{lem:blow_up_fcn}
    Let $G = (\vertexset, \arcset, w)$ be a weighted directed graph with no self-loops, $\groundset$ a set with $|\groundset| = n$, $n / |\vertexset| \in \mathbb{N}$ and $G'$ the graph refinement instance of $G$ with vertex set $\groundset$.  
    If $g:2^{\groundset} \to \R_{\ge 0}$ is the graph cut function corresponding to $G'$, for every $x \in [0, 1]^{\groundset}$, 
    \begin{equation}
    \label{eqn:refinement_expression}
        g(x) = \sum_{i, j \in V} w_{i, j} \proj{G}(x)_i (1-\proj{G}(x)_j) \,,
    \end{equation} 
\end{lemma}

We defer the proof of \Cref{lem:blow_up_fcn}, which is elementary, to \Cref{apx:sec:proofs_hardness}. 
We now turn our attention to the machinery that allows us to construct a smoothing and decoy pair $(\Fhat, \decoy)$ of the graph cut function $f$ corresponding to the graph instance in \Cref{fig:partititon} that,  
after only one round of $\poly(n)$ queries, only reveals the coarse partition $(\partone, \parttwo)$ (recall \Cref{sec:approach} for a discussion on this). 
In particular, a smoothing function is a function that approximates $f$ everywhere up to some small error; a decoy function is a function with the following properties: (1) for queries $S$ that are proportionally balanced over the sets $\partone_1, \partone_2, \parttwo_1, \parttwo_2$, outputs values that only depend on $|S \cap (\partone_1 \cup \partone_2)|$ and $|S \cap (\parttwo_1 \cup \parttwo_2)|$, (2) is equal to the smoothing function on such $S$, and (3) has a considerably smaller optimal value than the smoothing function. 

Note that in the first round, if the partition $\partit$ is randomly chosen among all possibilities, with high probability, every set $S$ will be proportionally balanced among the four parts, meaning $\frac{|S \cap T|}{|T|}$ will be roughly the same for all $T \in \{\partone_1, \partone_2, \parttwo_1, \parttwo_2\}$. 
Thus, a round of simultaneous $\poly(n)$ queries would obtain values that make it impossible to distinguish between the objective function being the smoothing or the decoy function. 
Consequently, the existence of a smoothing and decoy functions allow us to only show the coarse structure, namely $\partone = \partone_1 \sqcup \partone_2$ and $\parttwo = \parttwo_1 \sqcup \parttwo_2$, thus hiding the structure that would allow to get an approximation ratio larger than $0.4955$. 

To formalize the idea of hiding the fine-grained partition $\partit = (\partone_1, \partone_2, \parttwo_1, \parttwo_2)$ of $\groundset$, we define the notion of an \textit{$(\eps, \delta)$-tight mask} in \Cref{def:hiding_struct} below. 
This notion captures pairs $(\Fhat, \decoy)$ of a smoothing and decoy function for a more general class of functions $F$ than submodular functions. 

\begin{definition}[$(\eps, \delta)$-tight Masks]
\label{def:hiding_struct}
    Let $F:[0,1]^{n} \to \R$ be a continuous function, $\partitmat,\projmat \in\mathbb{R}^{n\times n}$ be doubly-stochastic, orthogonal projection matrices, and $\OPT = \max_{x \in [0,1]^{n}} F(x)$. 
    We say that a pair of functions $(\Fhat, \decoy)$ is an $(\eps, \delta)$-tight $(\partitmat, \projmat)$-mask for $F$ if the following hold: 
    \begin{enumerate}
        \item For all $x \in [0, 1]^{n}$, $\decoy(x) = \Fhat(\partitmat x)$. 
        \item For all $x \in [0, 1]^{n}$, $|F(x) - \Fhat(x)| \le \eps \cdot \OPT$. 
        \item Whenever $\|x - \projmat x\| \le \delta$, $\decoy(x) = \Fhat(x)$, and the value is determined by $\partitmat x$. 
        \item $\Fhat$ and $\decoy$ are non-negative and their
        first partial derivatives are absolutely continuous. Additionally, for almost every $x \in [0, 1]^n$, $\frac{\partial^2 \Fhat(x)}{\partial x_i \partial x_j}, \frac{\partial^2 \decoy(x)}{\partial x_i \partial x_j} \le 0$ for all $i, j \in [n]$. 
    \end{enumerate}
\end{definition}

For an orthogonal projection matrix $\projmat$, 
we say $x \in [0, 1]^n$ is $(\delta, \projmat)$-balanced if $\|x - \projmat x\| \le \delta$. 
Informally, an $(\eps, \delta)$-tight $(\partitmat, \projmat)$-mask is a pair $(\Fhat, \decoy)$ of a smoothing and a decoy function that hides any structure of $F$ beyond the set $\{\partitmat x \mid x \in [0, 1]^n\}$ (other than what is given by the second-derivative properties of $F$), when a batch of $(\delta, \projmat)$-balanced queries is made. 
Hence, in a sense, we can view the construction of $(\Fhat, \decoy)$ as a ``mask'' for the structure of $F$ outside of $\{\partitmat x \mid x \in [0, 1]^n\}$, as output of $\Fhat$ on a set of $(\delta, \projmat)$-balanced points $y$ coincides with $\Fhat(\partitmat y)$. 
In our applications, we always set $\projmat \in \mathbb{R}^{\groundset \times \groundset}_{\ge 0}$ to be the orthogonal projection onto $\mathrm{span}\{\vecone_{\groundset}\}$ and $\partitmat$ as the orthogonal projection onto $\mathrm{span}\{\vecone_{\partone}, \vecone_{\parttwo}\}$ for a partition $\groundset = \partone \sqcup \parttwo$. 

Item 4 from \Cref{def:hiding_struct} helps us in the following manner. 
If, in the context of \Cref{def:hiding_struct}, $F$ is the multilinear extension of the cut function $f$ (corresponding to our weighted directed graph), 
once we obtain an $(\partitmat, \projmat)$-mask $(\Fhat, \decoy)$ for $f$, 
we can define submodular functions $\fhat, \hhat$ that constitute a suitable pair of a smoothing and decoy function for $f$. 
In particular, the second derivative condition ensures that defining $\fhat(S) = \Fhat(\vecone_{S})$ and $\hhat(S) = \decoy(\vecone_{S})$ yields that $\fhat, \hhat$ are both submodular. This follows from the following lemma, which is a consequence of Lemma 3.1 in \cite{vondrak2013symmetry} (item (2)).

\begin{lemma}[Lemma 3.1 in \cite{vondrak2013symmetry}]
\label{lem:cont_to_submodular}
    Let $F:[0, 1]^{\groundset} \to \R$ be continuously differentiable, with first partial derivatives absolutely continuous along every coordinate line. 
    Provided that 
    $\frac{\partial^2 F(x)}{\partial x_i \partial x_j} \le 0$ almost surely on $[0, 1]^{\groundset}$ and $i, j \in \groundset$, 
    $f:2^{\groundset} \to \R$ defined as $f(S) = F(\vecone_{S})$ is submodular. 
\end{lemma}

We now present our result regarding the sufficient conditions on $F$, $\projmat$, and $\partitmat$ that enable the existence of an $(\eps, \delta)$-tight $(\partitmat, \projmat)$-mask for $F$. 
We prove this result, \Cref{lem:suff_mat_hiding_struct}, in \Cref{apx:sec:proofs_hardness}. For the rest of the paper, we define, for any set $\groundset$ and $\projmat \in [0,1]^{\groundset \times \groundset}$, $\projmat([0, 1]^{\groundset}) \defeq \{y \in [0, 1]^{\groundset} \mid y = \projmat x \text{ for some } x \in [0, 1]^{\groundset}\}$. 

\begin{lemma}
\label{lem:suff_mat_hiding_struct}
    Let $f:2^{\groundset} \to \R_{\ge 0}$ be submodular, $\OPT = \max_{S \subseteq \groundset} f(S)$, $F$ be the multilinear extension of $f$, and 
    $\partitmat, \projmat \in\mathbb{R}^{\groundset \times \groundset}_{\ge 0}$ be doubly-stochastic, orthogonal projection matrices. 
    Provided that $\partitmat \projmat = \projmat$ and that $\partitmat^\top \nabla F(x) = \nabla F(x)$ for all $x \in \projmat([0, 1]^{\groundset})$, for every $\eps > 0$, there exists a $\delta > 0$ and 
    an $(\eps, \delta)$-tight $(\partitmat, \projmat)$-mask for $F$. 
\end{lemma}

Intuitively, 
the condition $\partitmat \projmat = \projmat$ ensures that matrix $\projmat$ ``reveals less structure'' than $\partitmat$ and, along with the condition $\partitmat^\top \nabla F(x) = \nabla F(x)$ for all $x \in \projmat([0, 1]^n)$, ensures that the gradient of the function $F(\partitmat x)$, which we want to set as the decoy function up to some correction term involving $\|\projmat x - x\|_2^2$, 
coincides with that of the smoothing. 
For proving \Cref{thm:neg_res}, we set $\projmat$ as the matrix that projects vectors onto $\mathrm{Span}(\vecone_{\groundset})$ and $\partitmat$ as the matrix that averages coordinates of vectors $x$ among the two sides $\partone$ and $\parttwo$ of the coarse partition. 
Hence, the condition $\partitmat^\top \nabla F(x) = \nabla F(x)$ for all $x \in \projmat([0, 1]^n)$ requires that it is impossible to tell the difference between the objective function being $\hhat$ or $\hat{f}$ at sets $S$ that are perfectly ($0$-) balanced across $\partone_1, \partone_2, \parttwo_1$ and $\parttwo_2$. 

Now, consider a weighted directed graph $G = (\vertexset, \arcset, w)$ and a partition $\vertexset = \partone \sqcup \parttwo$ of its vertex set and let $f$ be its corresponding graph cut function. 
We show that if the vertices on the same side (in the same part) have the same weighted indegree and outdegree, then there exists a suitable pair $(\Fhat, \decoy)$ 
of a smoothing and a decoy function for $f$. This is captured by \Cref{lem:smoothing} below.

\begin{lemma}
\label{lem:smoothing}
    Let $\vertexset = \partone \sqcup \parttwo$, $\eps>0$, and $G = (V, \arcset, w)$ be a weighted directed graph with no self-loops such that the weighted in-degree and the weighted out-degrees are constant within $\partone$ and $\parttwo$. 
    Let $f_G$ be the cut function corresponding to $G$, $\projmat = \frac{1}{|\vertexset|} \vecone^{\vertexset \times \vertexset}$, and $\partitmat \in \R_{\ge 0}^{\vertexset \times \vertexset}$ so that $\partitmat x = (a \vecone_{\partone} + b \vecone_{\parttwo})$, where $a = \sum_{i \in \partone} x_i / |\partone|$ and $b = \sum_{i \in \parttwo} x_i / |\parttwo|$. 
    For every $\eps>0$, there exists, for some $\delta > 0$, an $(\eps, \delta)$-tight $(\partitmat, \projmat)$-mask $(\Fhat, \decoy)$ for $f_G$. 
\end{lemma}

\begin{proof}
    First, note that the only matrix $\partitmat \in \R_{\ge 0}^{\vertexset \times \vertexset}$ satisfying the condition in the lemma is 
    \[
    \partitmat_{i, j} = \begin{cases}
        \frac{1}{|\partone|}, \text{ if } i, j \in \partone, \\
        \frac{1}{|\parttwo|}, \text{ if } i, j \in \parttwo, \\
        0, \text{ otherwise.}
    \end{cases}
    \]
    Hence, it is clear that $\partitmat, \projmat$ are doubly-stochastic, orthogonal projection matrices. 
    Next, note that to show $\partitmat \projmat = \projmat$, it suffices to show that for any $y \in [0, 1]^{\vertexset}$, we have $\partitmat \projmat y = \projmat y$. By the definition of $\partitmat$, since for every $y \in [0, 1]^{\vertexset}$ the components of $\projmat y$ are all 
    identical, we have $\partitmat \projmat y = \projmat y$. 

    Finally, we show $\partitmat^\top \nabla F(x) = \nabla F(x)$ for all $x \in \projmat([0,1]^{\vertexset})$, where $F$ is the multilinear extension of $f_G$. Fix $x \in \projmat([0,1]^{\vertexset})$ and, since all components of $x$ are identical, let $\avged{x} = x_i, \enspace \forall i \in \vertexset$. Note that for every $i \in \vertexset$, 
    \[
    [\nabla F(x)]_i = (1-\avged{x}) d^+(i) - \avged{x} d^{-}(i) \,.
    \]
    Thus, $[\nabla F(x)]_i = [\nabla F(x)]_j$ when either $i, j \in \partone$ or $i, j \in \parttwo$. 
    By definition of $\partitmat$ and since $\partitmat$ is symmetric, we have that $\partitmat^\top \nabla F(x) = \partitmat \nabla F(x) = \nabla F(x)$. 
    Note that this suffices for the proof as $f_G$ is submodular and 
    thus, all conditions of \Cref{lem:suff_mat_hiding_struct} are satisfied. 
\end{proof}

Using \Cref{lem:smoothing}, we show that a 
refinement of a graph $G$ that respects the conditions in \Cref{lem:smoothing} can be used to hide the fine-grained partition and thus prove a certain upper bound $\gamma$ on the best approximation ratio achievable for non-adaptive algorithms. 
The quantity $\gamma$ depends on the specific graph $G$, and it represents the best expected approximation ratio an algorithm can obtain if it outputs a set $S$ 
that includes random fractions $a$ and $b$ of elements in clusters corresponding to $\partone$ and $\parttwo$ respectively. 
This result is formally stated below. 

\begin{lemma}
\label{lem:suff_struct_hiding}
    Let $\vertexset = \partone \sqcup \parttwo$, $\eps>0$, and $G = (V, \arcset, w)$ be a weighted directed graph with no self-loops such that the weighted in-degree and the weighted out-degrees are constant within $\partone$ and $\parttwo$. 
    Let $f_G$ be the graph cut function corresponding to $G$, $\OPT = \max_{S \subseteq \vertexset} f_G(S)$, and $\overline{\OPT} = \max_{a, b \in [0,1]} f_G(a \vecone_{\partone} + b \vecone_{\parttwo})$, and $\gamma = \frac{\overline{\OPT}}{\OPT}$. Then, for any $\eps>0$, no polynomial-query non-adaptive algorithm can obtain an approximation ratio of $(1 + \eps) \gamma$. 
\end{lemma}

The quantity $\gamma$ in \Cref{lem:suff_struct_hiding} can be thought of a ``symmetry gap of non-adaptive algorithms'' and is very similar in spirit to the symmetry gap in \cite{vondrak2013symmetry} (see, e.g., Definition 1.6 in \cite{vondrak2013symmetry}). 

\begin{proof}[Proof of \Cref{lem:suff_struct_hiding}]
    Let $\eps' \in (0, 1)$ be a fixed number that we fix later and $n$ be a large enough number so that $m = n/|\vertexset|$ is integer. Define $\projmat \in\mathbb{R}_{\ge 0}^{\vertexset \times \vertexset}$ as $\projmat = \vecone \vecone^\top \frac{1}{|\vertexset|} $ and $\partitmat \in\mathbb{R}_{\ge 0}^{\vertexset \times \vertexset}$ so that 
    for every $i \in \partone$, $[\partitmat x]_i = \sum_{j \in \partone} \frac{x_j}{|\partone|}$ and for every $i \in \parttwo$, $[\partitmat x]_i = \sum_{j \in \parttwo} \frac{x_j}{|\parttwo|}$ (i.e., $\partitmat_{i, j} = \frac{1}{|\partone|}$ if $i, j \in \partone$ and $\partitmat_{i, j} = \frac{1}{|\parttwo|}$ if $i, j \in \parttwo$ and $\partitmat_{i, j} = 0$ otherwise). 
    Hence, for every $x \in [0, 1]^{\vertexset}$ $\partitmat x = (a \vecone_{\partone} + b \vecone_{\parttwo})$, where $a = \sum_{i \in \partone} x_i / |\partone|$ and $b = \sum_{i \in \parttwo} x_i / |\parttwo|$. 
    Thus, by \Cref{lem:smoothing}, there exists an $(\eps', \delta)$-tight $(\partitmat, \projmat)$-mask $(\Fhat_G, \decoy_G)$ for $f_G$ some $\delta > 0$.

    We now describe our family $\fam$ of hard functions. Let $\groundset$ be a set with $|\groundset| = n$. 
    For every partition $\partit = (\groundset_i)_{i \in \vertexset}$ corresponding to a refinement $G'$ of $G$, we define a hard function $f_{\partit}$ as follows. 
    Define $\Fhat_{\partit}, \decoy_{\partit}: [0,1]^{\groundset} \to \R_{\ge 0}$ as $\Fhat_{\partit}(x) = \Fhat_G \circ \proj{G}(x)$ and $\decoy_{\partit}(x) = \decoy_G \circ \proj{G}(x)$. 
    Now, we let $f_{\partit}: 2^{\groundset} \to \R_{\ge 0}$ be defined as $f_{\partit}(S) = \Fhat_{\partit}(\vecone_{S})$ for all $S \subseteq \groundset$. Note that by item (4) of \Cref{def:hiding_struct}, linearity of $\proj{G}(x)$, and \Cref{lem:cont_to_submodular}, $f_{\partit}$ is indeed submodular, and it is non-negative by definition. 
    Consequently, our family of hard functions is $\fam = \{f_{\partit}\}_{\partit}$ where $\partit \text{ is a partition corresponding to a refinement of } G$. 

    Next, we prove some properties for every $f_{\partit}$. 
    Fix one such instance, let $G'$ be the graph refinement instance corresponding to $\partit$, and $X_i$ the subset of $\groundset$ corresponding to $i$ for every $i \in \vertexset$. 
    Let $O$ be an optimal cut of $G$ and $S_{O} = \cup_{i \in O} X_i$ and note that $\proj{G}(\vecone_{S_{O}}) = \vecone_{O}$. Thus, we obtain 
    \begin{equation}
    \label{eqn:max_of_smoothing}
        \max_{S \subseteq \groundset} f_{\partit}(S) \ge f_{\partit}(S_O) \ge (1-\eps') \OPT \,,
    \end{equation}
    where for the last inequality we used item (2) of \Cref{def:hiding_struct}. 
    Additionally, by item (1) of \Cref{def:hiding_struct}, we have that for every $x \in [0,1]^{\vertexset}$, $\decoy_G(x) = \Fhat_G(a \vecone_{\partone} + b \vecone_{\parttwo})$, where $a = \sum_{i \in \partone} x_i / |\partone|$ and $b = \sum_{i \in \parttwo} x_i / |\parttwo|$, for all $x \in [0, 1]^{\vertexset}$. Thus, by using again item (2) of \Cref{def:hiding_struct}, we obtain 
    \begin{equation}
    \label{eqn:max_of_decoy}
        \max_{y \in [0,1]^{\groundset}} \decoy_{\partit}(y) \le \overline{\OPT} + \eps' \cdot \OPT \,.
    \end{equation}
    
    Finally, we prove that, for any deterministic algorithm $\algo$, if 
    $f_{\partit}$ is a function chosen uniformly at random from 
    $\fam$ (here $\partit$ is its corresponding partition of $\groundset$), 
    the expectation of the output of $\algo$ is upper bounded by $(1+\eps) \gamma$. Note that, by Yao's minimax principle, it follows that no non-adaptive algorithm, possibly randomized can achieve a $(1+\eps) \gamma$ approximation ratio. 
    For this, for every $S \subseteq \groundset$, we write $x(S) \in [0, 1]^{\vertexset}$ to mean the vector satisfying $x(S)_i = \frac{|S \cap \groundset_i|}{|\groundset_i|}$ for every $i \in \vertexset$. 
    
    Let $\hat{S}$ denote the output of $\algo$ and $\Tilde{S}$ be the output of $\algo$ if every query $S$ were instead answered with $\decoy_G(x(S))$. We first show that for $n$ large enough, $\Pr[\hat{S} \ne \Tilde{S}] \le \frac{1}{n^2}$. 
    For this, note that since $n$ was picked to be large enough, we have that, for every $i, j \in \vertexset$, for every $S$ queried, 
    \begin{equation}
    \label{eqn:whp_balance}
        |x(S)_i - x(S)_j| < \delta / |\vertexset|, \quad \text{with high probability}\,.
    \end{equation}
    Thus, by item (3) of \Cref{def:hiding_struct}, the answer to every query $S$ made is $f_{\partit}(S) = \decoy_G(x(S))$. 
    Since $\algo$ is deterministic, for $n$ large enough, $\Pr[\hat{S} \ne \Tilde{S}] \le \frac{1}{n^2}$. Consequently, we obtain 
    \begin{equation}
    \label{ineq:dist_from_decoy}
        \E[f_{\partit}(\hat{S})] \le \E[f_{\partit}(\Tilde{S})] + \frac{(1 + \eps') \OPT}{n^2} \,.
    \end{equation}

    Next, note that conditioned on the memberships of $\groundset_{\partone}$ and $\groundset_{\parttwo}$, defined as $\groundset_{\partone} = \cup_{i \in \partone} \groundset_i, \groundset_{\parttwo} = \cup_{i \in \parttwo} \groundset_i$, $\Tilde{S}$ is fixed (i.e., $\Tilde{S}$ only depends on $\groundset_{\partone}$ and $\groundset_{\parttwo}$). 
    Hence, for $a = \frac{|\Tilde{S} \cap \groundset_{\partone}|}{|\groundset_{\partone}|}$ and $b = \frac{|\Tilde{S} \cap \groundset_{\parttwo}|}{|\groundset_{\parttwo}|}$, we have that, with high probability, $|x(\Tilde{S})_i - a|, |x(\Tilde{S})_j - b| < \delta / |\vertexset|$ for every $i \in \partone, j \in \parttwo$. 
    Therefore, by Hoeffding's inequality and the fact that $\|\nabla \Fhat_G(y) \|_1 \le O(1) \cdot \OPT$ for all $y \in [0,1]^{\vertexset}$,\footnote{This holds since $\Fhat_G$ has continuous first-order derivatives that are independent of $m$.} with high probability, 
    $|\Fhat_G(x(\Tilde{S})) - \decoy_G(x(\Tilde{S}))| \le O(\frac{\log m}{\sqrt{m}}) \cdot \OPT$ (recall that $m = n/|\vertexset|$). 
    For $n$ large enough, 
    $n^{1/4} \ll \frac{\sqrt{m}}{\log m}$ and thus, 
    \[
    \E[f_{\partit}(\Tilde{S})] \le \E[\decoy_G(a \vecone_{\partone} + b \vecone_{\parttwo})] + \frac{\OPT}{\gamma n^{1/4}} \le \left(1 + O\left(\frac{1}{\gamma n^{1/4}} \right)\right) \overline{\OPT} + \eps' \OPT \,.
    \]
    where for the last inequality we used \eqref{eqn:max_of_decoy}. 
    By \eqref{ineq:dist_from_decoy}, we obtain 
    \[
    \E[f_{\partit}(\hat{S})] \le \left(1 + O\left(\frac{1}{\gamma n^{1/4}} + \frac{1+\eps'}{\gamma n^2}\right)\right) \overline{\OPT} + \eps' \OPT \,.
    \]
    Thus, by \eqref{eqn:max_of_smoothing}, picking $\eps'$ to be small enough, the approximation ratio is at most $\frac{\gamma + 2 \eps'}{1-\eps'} < \gamma (1+\eps)$. 
\end{proof}

We now prove our main result on the hardness of approximation for non-adaptive algorithms. 

\begin{proof}[Proof of \Cref{thm:neg_res}] 
    Let $G = (\vertexset, \arcset, w)$ be a $6$-vertex weighted directed graph with vertex set $\vertexset = \{\lcpartone_{1,1}, \lcpartone_{1,2}, \lcpartone_{2}, \lcparttwo_{1}, \allowbreak \lcparttwo_{2,1}, \lcparttwo_{2,2}\}$. 
    Let $\partone_1 = \{\lcpartone_{1,1}, \lcpartone_{1,2}\}$, $\partone_2 = \{\lcpartone_{2}\}$, $\parttwo_1 = \{\lcparttwo_{1}\}$, and $\parttwo_2 = \{\lcparttwo_{2,1}, \lcparttwo_{2,2}\}$. 
    For every \(T,T'\in\{A_1,A_2,B_1,B_2\}\) with \(T\neq T'\), and every \(i\in T,j\in T'\), we set \(w_{i,j}=w_{T,T'}/(|T|\cdot|T'|)\). 
    We now set $w$ so that 
    $w_{\partone_1, \partone_2} = 8$, $w_{\partone_2, \partone_1} = 9$, $w_{\parttwo_1, \parttwo_2} = 8$, $w_{\parttwo_2, \parttwo_1} = 9$, $w_{\partone_1, \parttwo_2} = 10$, and $w_{\parttwo_2, \partone_1} = 7$, as in \Cref{fig:partititon}. Unspecified weights are $0$.

    Now, note that the weighted in-degrees and out-degrees of vertices in $\partone_1 \cup \partone_2$ are $8, 9$ respectively. The weighted in-degrees and out-degrees of vertices in $\parttwo_1 \cup \parttwo_2$ are $9, 8$ respectively. 
    Note that $f_G(\partone_1 \cup \parttwo_1) = 26$, so $\OPT \ge 26$. Additionally, note that for any $a, b \in [0, 1]$, we have $f_G(a \vecone_{\partone} + b \vecone_{\parttwo}) = 17 [a (1-a) + b(1-b)] + 10 a (1-b) + 7 b (1-a)$. 
    Now, the expression $17 [a (1-a) + b(1-b)] + 10 a (1-b) + 7 b (1-a)$ has the maximum value $\frac{219}{17}$, attained when $(a, b) = (\frac{10}{17}, \frac{7}{17})$. Hence, \Cref{lem:suff_struct_hiding} implies that for every $\eps>0$, no non-adaptive polynomial-query algorithm can obtain an approximation ratio of $(1+\eps) \gamma $, where $\gamma = \frac{219}{26 \cdot 17} < 0.49549$. 
    Consequently, this establishes the desired conclusion. 
\end{proof}

\section*{Statement of AI Use}
We used GPT 5.6-Sol to obtain a proof of the $\sqrt{2}-1$ approximation ratio in \Cref{thm:positive_res}, though we found the proposed $\mathsf{SignSweep}$ algorithm ourselves. 
We used GPT 6-Astra for obtaining our hardness results in \Cref{thm:neg_res}. 
We verified and digested the proofs. We then wrote the proofs in the main body in our own words and edited some of the proofs in the appendix that were initially drafted by GPT 6.2-Astra and GPT 6.3-Astra. 
Additionally, we used GPT 5.6-Sol, GPT 6-Astra, GPT 6.2-Astra and GPT 6.3-Astra for general discussions about the problem. 

\bibliographystyle{alpha}
\bibliography{bib}

\appendix
\section{Warm-up and Omitted Proofs from \Cref{sec:prelims,sec:non-adaptive}}
\label{apx:sec:algorithms}

In this section, we present several proofs that pertain to our algorithmic results (i.e., the approximation ratios we prove for the algorithms we consider). 
In \Cref{apx:sec:warmup}, we provide a warm-up analysis of a factor
of $\nf1e - o(1)$ approximation for the \PermutationGreedy{} algorithm and discuss where the analysis loses. 
In \Cref{apx:sec:basic-proofs,apx:sec:expected-details,apx:sec:one-dimensional}, we provide the proofs that were omitted from \Cref{sec:basic-facts,sec:expected-prefix}. 
Finally, in \Cref{apx:sec:tightness}, we show that the one-dimensional lower bound in \Cref{lem:one-dimensional} is tight under its stated hypotheses.

\subsection{Warm-up: A $(1/e - o(1))$ Guarantee and Where It Loses}
\label{apx:sec:warmup}

As mentioned in \Cref{sec:algorithms}, 
to motivate \SignSweep{} and its analysis, we first give a simple analysis of \PermutationGreedy{}.
In this subsection only, assume that $f$ is nonnegative, and write $a_t \defeq \E[f(G_t)]$.

Now consider step $t+1$.
The element $e_{t+1}$ is uniformly distributed over the $n - t$ elements of $\groundset \setminus P_t$, and \PermutationGreedy{} gains exactly $f(e_{t+1} \mid G_t)_+$, so
\begin{equation}
\label{eq:warmup-step}
\E\bigl[f(G_{t+1}) - f(G_t) \mid e_1, \ldots, e_t\bigr]
= \frac{1}{n-t} \sum_{e \in \groundset \setminus P_t} f(e \mid G_t)_+
= \frac{D_f^+(G_t)}{n-t} \,.
\end{equation}
The second equality extends the sum to all of $\groundset$: every $e \in G_t$ has $f(e \mid G_t) = 0$, and every $e \in P_t \setminus G_t$ has $f(e \mid G_t)_+ = 0$ by submodularity and noting that an element rejected at step $s$ has nonpositive marginal at $G_s$. 
Next,
\begin{equation}
\label{eq:warmup-chain}
D_f^+(G_t) \ge f(G_t \cup O) - f(G_t) \ge f(P_t \cup O) - f(G_t) \,.
\end{equation}
The first inequality is \Cref{lem:local-move} with $S = G_t$.
For the second, $P_t \cup O$ is obtained from $G_t \cup O$ by adding the elements of $P_t \setminus G_t$ one at a time. As every element rejected at step $s$ satisfies $f(e \mid G_s) \le 0$, by submodularity we obtain that each such element added has nonpositive marginal $f(e \mid G_t) \le 0 \enspace \text{for every } e \in P_t \setminus G_t$, which implies $f(G_t \cup O) \ge f(P_t \cup O)$. 
Taking expectations in \eqref{eq:warmup-step} and \eqref{eq:warmup-chain}, and applying \Cref{cor:prefix} to the uniformly random $t$-element set $P_t$ together with $f(\groundset) \ge 0$, we obtain
\begin{equation}
\label{eq:warmup-recursion}
a_{t+1} - a_t
\ge \frac{\E[f(P_t \cup O)] - a_t}{n-t}
\ge \frac{1}{n-t} \Bigl(\Bigl(1 - \frac{t}{n}\Bigr) \OPT - a_t\Bigr) \,.
\end{equation}
Rearranging, $a_{t+1}/(n-t-1) \ge a_t/(n-t) + \OPT/(n(n-t-1))$ for $t \le n-2$.
Since $a_0 = f(\varnothing) \ge 0$, summing these inequalities gives, for $1 \le k \le n$,
\[
a_{n-k} \ge \frac{k}{n} \sum_{j=k}^{n-1} \frac{1}{j}\, \OPT \ge \frac{k}{n} \ln\Bigl(\frac{n}{k}\Bigr) \OPT \,.
\]
The function $y \mapsto y \ln(1/y)$ is maximized at $y = 1/e$, with value $1/e$.
Since \PermutationGreedy{} never decreases the value of its solution, taking $k = \lceil n/e \rceil$ gives $\E[f(G)] \ge a_{n-k} \ge (1/e - o(1))\, \OPT$.

\paragraph{Where the analysis loses.}
The guaranteed progress in \eqref{eq:warmup-recursion} is proportional to $(1 - t/n)\OPT - a_t$.
It vanishes once the value $a_t$ of the solution catches up with $(1 - t/n)\OPT$, and the resulting bound on $a_t$ peaks at time $t \approx (1 - 1/e)\, n$.
After that, the only thing the analysis uses is that greedy never decreases its value.
There are two sources of slack.

First, the analysis measures progress against greedy's own solution $G_t$, while the only information it uses about the prefix is the second inequality in \eqref{eq:warmup-chain}.
We may as well charge the progress to the prefix directly.
Since $G_t \subseteq P_t$, diminishing returns gives $D_f^+(G_t) \ge D_f^+(P_t)$, so by \eqref{eq:warmup-step} the expected gain at step $t+1$ is at least
\[
\frac{D_f^+(P_t)}{n-t} = \E\bigl[f(e_{t+1} \mid P_t)_+ \bigm| e_1, \ldots, e_t\bigr] \,,
\]
the expected positive part of the next prefix marginal.
Summing over $t$, greedy collects in expectation at least $f(\varnothing)$ plus the sum of the positive prefix marginals.
By \Cref{lem:shared-pathwise}, \SignSweep{} also obtains a value of at least \(f(\varnothing)+\sum_t(g_t)_+\), 
and it does not depend on the algorithm's decisions; this is why \SignSweep{} can be non-adaptive.
By \Cref{lem:local-move} with $S = P_t$, the progress is now at least $\bigl(\E[f(P_t \cup O)] - \E[f(P_t)]\bigr)/(n-t)$: it is controlled by the value of the prefix rather than by the value of the solution.

Second, the analysis only uses single-element additions, that is, positive marginals.
The negative prefix marginals also carry information.
They correspond to improving single-element deletions, which \Cref{lem:local-move} relates to $f(P_t \cap O)$.
Moreover, the value of the prefix changes by the positive minus the negative prefix marginal at each step.
Thus, the prefix is only valuable once
enough positive mass has been collected. 
These observations point out the weakness in the bound above. 

In the main body, \Cref{sec:pathwise} proves the first observation for both algorithms, and \Cref{sec:expected-prefix} tracks both the positive and negative prefix marginals to bound their expected sum.

\subsection{Proofs of the Folklore Facts On Marginal Bounds}
\label{apx:sec:basic-proofs}

Here, we prove \Cref{lem:closure} and \Cref{lem:random-sampling}, stated in \Cref{sec:prelims}, as well as \Cref{lem:local-move,cor:prefix}, stated in \Cref{sec:basic-facts}. 

\begin{proof}[Proof of \Cref{lem:closure}]
For (i), taking complements exchanges unions and intersections, so
\[
f^c(A) + f^c(B) = f(\groundset \setminus A) + f(\groundset \setminus B) \ge f\bigl(\groundset \setminus (A \cap B)\bigr) + f\bigl(\groundset \setminus (A \cup B)\bigr) = f^c(A \cap B) + f^c(A \cup B) \,.
\]
For (ii), $(S \cup A) \cup (S \cup B) = S \cup (A \cup B)$ and $(S \cup A) \cap (S \cup B) = S \cup (A \cap B)$, so submodularity of $f$ at $S \cup A$ and $S \cup B$ gives $f_S(A) + f_S(B) \ge f_S(A \cup B) + f_S(A \cap B)$.
For (iii), submodularity gives $f(A \cup B) \le f(A) + f(B) - f(A \cap B)$, and $f(A \cap B) = f(\varnothing) \ge 0$ for disjoint $A, B$.
The bound for $f(\varnothing) = 0$ follows by adding the elements of $T$ one at a time.
\end{proof}

\begin{proof}[Proof of \Cref{lem:random-sampling}]
Let $\ext$ be the \lovasz extension of $f$,
\[
\ext(y) \defeq \E_{\theta \sim \operatorname{Unif}[0,1]}\bigl[f(\{e \in \groundset : y_e > \theta\})\bigr], \qquad y \in [0,1]^{\groundset} \,.
\]
Since $f$ is submodular, $\ext$ is convex~\cite{lovasz1983submodular}, and $\ext(\vecone_S) = f(S)$ for every $S \subseteq \groundset$.
Thus, for any random set $R$, Jensen's inequality gives
\[
\E[f(R)] = \E[\ext(\vecone_R)] \ge \ext(\E[\vecone_R]) \,.
\]
For $0 \le \lambda \le 1$, the definition of the \lovasz extension gives
\[
\ext(\lambda \vecone_A) = (1 - \lambda)\, f(\varnothing) + \lambda\, f(A) \,.
\]
For $R = A(p)$, the marginal assumption says exactly that $\E[\vecone_R] = p\, \vecone_A$.
Substitution into the Jensen bound proves the claim.
\end{proof}

\begin{proof}[Proof of \Cref{lem:local-move}]
By \Cref{lem:closure}(ii), the conditioned function $f_S$ is submodular with $f_S(\varnothing) = 0$, so it is subadditive by \Cref{lem:closure}(iii).
Since $f_S(\{e\}) = f(e \mid S)$, this gives
\[
f(S \cup O) - f(S) = f_S(O) \le \sum_{e \in O} f(e \mid S) \le \sum_{e \in \groundset} f(e \mid S)_+ = D_f^+(S) \,.
\]
For the second inequality, apply the first to the complement $f^c$, which is submodular by \Cref{lem:closure}(i), with the set $\groundset \setminus S$ and the optimal set $\groundset \setminus O$ of $f^c$ (optimal since $f^c(\groundset \setminus O) = f(O)$).
Since $f^c\bigl((\groundset \setminus S) \cup (\groundset \setminus O)\bigr) = f(S \cap O)$ and $f^c(\groundset \setminus S) = f(S)$, \eqref{eq:deletion-complement} gives $f(S \cap O) \le f(S) + D_f^-(S)$.
\end{proof}

\begin{proof}[Proof of \Cref{cor:prefix}]
Every element of $\groundset$ belongs to $P_k$ with probability $p = k/n$, so the first inequality is \Cref{lem:random-sampling} with $A = \groundset$ and $p = \frac{k}{n}$.
Likewise, $P_k \cap O$ is a random subset of $O$ in which every element has marginal probability $k/n$; this gives the second inequality directly.
For the third, note that $P_k \cup O$ is a random superset of $O$ in which every element in $\groundset \setminus O$ has marginal probability $k/n$. 
Thus, applying \Cref{lem:random-sampling} to submodular $f_O$ with $A = \groundset \setminus O$ and $p = k / n$, we obtain 
\[
\E[f(P_k \cup O)] \ge \OPT +  \frac{k}{n} f_O(\groundset \setminus O) + \left(1-\frac{k}{n}\right) f_O(\emptyset) = \frac{k}{n} f(\groundset) + \left(1-\frac{k}{n}\right) \OPT \,.
\] 
\end{proof}

\subsection{Omitted Details from \Cref{sec:expected-prefix}}
\label{apx:sec:expected-details}

Throughout this subsection, we use the notation introduced in \Cref{sec:expected-prefix}: the thresholds $\tau_e$, the sets $R_x$, the functions $p$, $u$, $v$, the excess $z$, and $a, b, A, B$.

\begin{proof}[Proof of \Cref{lem:cont_version_marginals}]
    Note that almost surely,
\[
\sum_{t=1}^n(g_t)_+
=\sum_{e\in X}f(e\mid R_{\tau_e}-e)_+.
\]
Taking expectations and integrating over \(\tau_e\), independently of all other thresholds, immediately gives
\[
\mathbb E\left[\sum_t(g_t)_+\right]
=\sum_{e\in X}\int_0^1
\mathbb E[f(e\mid R_x-e)_+]\,dx
=\int_0^1u(x)\,dx.
\]
Similarly, almost surely, we have
\[
\sum_{t=1}^n(g_t)_-
=\sum_{e\in X}f(e\mid R_{\tau_e}-e)_-.
\]
Since \(\tau_e\) is uniform on \([0,1]\) and independent of all other thresholds, taking expectations and integrating over \(\tau_e\) gives
\[
\begin{aligned}
\mathbb E\left[\sum_{t=1}^n(g_t)_-\right]
&=\sum_{e\in X}\mathbb E\left[f(e\mid R_{\tau_e}-e)_-\right]\\
&=\sum_{e\in X}\int_0^1
\mathbb E\left[f(e\mid R_x-e)_-\right]\,dx\\
&=\int_0^1v(x)\,dx.
\end{aligned}
\]

Finally, for every fixed $x$, $R_x$ includes each element independently with probability $x$, so $p(x) = F(x \vecone_{\groundset})$, where $F$ is the multilinear extension of $f$.
In particular, $p$ is a polynomial.
Conditioning on whether $e \in R_x$ shows that $F$ is affine in each coordinate, and that its partial derivative in coordinate $e$ at the point $x \vecone_{\groundset}$ equals $\E[f((R_x - e) + e) - f(R_x - e)]$.
By the chain rule,
\begin{equation}
\label{eq:path-derivative}
\begin{aligned}
p'(x)
&= \sum_{e \in \groundset} \E\bigl[f((R_x - e) + e) - f(R_x - e)\bigr] \\
&= \sum_{e \in \groundset} \E[f(e \mid R_x - e)] = u(x) - v(x) \,.
\end{aligned}
\end{equation}
The last equality uses $y = y_+ - y_-$.
This proves \eqref{eq:uvp-identities}, as desired. 
\end{proof}

\subsection{Proof of the One-Dimensional Lower Bound}
\label{apx:sec:one-dimensional}

Here, we prove \Cref{lem:one-dimensional}, whose statement we recall.

\OneD*

\begin{proof}[Proof of \Cref{lem:one-dimensional}]
For fixed $A, B \ge 0$, we may collect all the information used above into the following one-dimensional minimization problem $\mathcal{P}_{A,B}$:
\[
\begin{array}{ll}
\text{minimize} & \displaystyle \int_0^1 u(x)\, dx \\[2mm]
\text{over} & u : [0,1] \to \R_{\ge 0} \quad \text{integrable}, \\
& z : [0,1] \to \R_{\ge 0} \quad \text{absolutely continuous}, \\[1mm]
\text{subject to} & z(0) = z(1) = 0, \\[1mm]
& \displaystyle u(x) \ge A - \frac{z(x)}{1-x}, \\[2mm]
& u(x) \ge A - B + z'(x), \\[1mm]
& \displaystyle u(x) \ge A + z'(x) - \frac{z(x)}{x} \,.
\end{array}
\qquad (\mathcal{P}_{A,B})
\]
The three inequalities are required almost everywhere on $(0,1)$.
The functions $u, z$ constructed above form a feasible solution, and \Cref{lem:one-dimensional} states precisely that the value of $\mathcal{P}_{A,B}$ is at least $A/\sqrt{2} - (1 - 1/\sqrt{2})\, B$.

Let $(u, z)$ be as in \Cref{lem:one-dimensional}, that is, feasible for $\mathcal{P}_{A,B}$, and put $\Delta = A - B$.
We combine the three inequalities in \eqref{eq:three-bounds} with $u \ge 0$ so that the terms involving $z$ telescope.
Use the drift bound $u \ge \Delta + z'$ on a left interval, the trivial bound $u \ge 0$ on a right interval, and a convex combination of the addition and deletion bounds in between.

Choose a cutoff $0 < \phi < 1/2$, to be determined, and put $\rho = 1 - 2\phi$, the length of the middle interval.
On $[\phi, 1-\phi]$, give the addition and deletion bounds weights $1 - r(x)$ and $r(x)$.
Their weighted sum is
\[
u(x) \ge A + r(x) z'(x) - \Bigl(\frac{1-r(x)}{1-x} + \frac{r(x)}{x}\Bigr) z(x) \,.
\]
We choose $r$ so that the last two terms are exactly $(r z)'(x)$.
This forces
\[
r'(x) = -\frac{1-r(x)}{1-x} - \frac{r(x)}{x},
\qquad \text{equivalently} \qquad
\bigl(x(1-x)\, r(x)\bigr)' = -x \,.
\]
Thus $x(1-x)\, r(x) = K - x^2/2$ for a constant $K$.
After integration, the left interval contributes $z(\phi)$, while the middle interval contributes $r(1-\phi)\, z(1-\phi) - r(\phi)\, z(\phi)$.
To ensure these terms cancel, 
we require $r(\phi) = 1$ and $r(1-\phi) = 0$.
The second condition gives $K = (1-\phi)^2/2$, and substituting this into the first gives $4\phi - 2\phi^2 - 1 = 0$; hence
\[
\phi = 1 - \frac{1}{\sqrt{2}}, \qquad K = \frac14, \qquad r(x) = \frac{1 - 2x^2}{4x(1-x)}, \qquad \rho = \sqrt{2} - 1 \,.
\]
These are valid convex weights: $1 - 2x^2 \ge 0$ for $x \le 1/\sqrt{2} = 1 - \phi$, and $4x(1-x) - (1 - 2x^2) = -(2x^2 - 4x + 1) \ge 0$ for $x \ge 1 - 1/\sqrt{2} = \phi$, so $0 \le r \le 1$ on $[\phi, 1-\phi]$.
On the middle interval we have therefore obtained
\[
u(x) \ge A + \bigl(r(x)\, z(x)\bigr)' \,.
\]
Here $r z$ is absolutely continuous on $[\phi, 1-\phi]$, because $r$ is smooth there and $z$ is absolutely continuous.

Integrating the three selected bounds makes the boundary terms in $z$ cancel:
\begin{align*}
\int_0^1 u(x)\, dx
&\ge \int_0^{\phi} (\Delta + z')\, dx + \int_{\phi}^{1-\phi} \bigl(A + (r z)'\bigr)\, dx + \int_{1-\phi}^1 0\, dx \\
&= \phi \Delta + z(\phi) + \rho A - z(\phi) \\
&= \phi (A - B) + \rho A = \frac{A}{\sqrt{2}} - \phi B \,.
\end{align*}
This is \eqref{eq:one-dimensional}, as desired. 
\end{proof}

\subsection{Tightness of the One-Dimensional Bound}
\label{apx:sec:tightness}

\begin{lemma}[\Cref{lem:one-dimensional} is sharp]
\label{rem:tight-relaxation}
There exist $u(x)$, $z(x)$, $A$, and $B$ respecting the conditions in 
\Cref{lem:one-dimensional} so that $\int_{0}^1 u(x) dx = \frac{A}{\sqrt{2}} - (1 - \frac{1}{\sqrt{2}}) B$. 
\end{lemma}

\begin{proof}
    To see this, fix $C > 0$, take $A = B = C/2$, put $\phi = 1 - 1/\sqrt{2}$, and set
\[
z(x) = \frac{C}{\sqrt{2}}\, x(1-x),
\qquad
u(x) =
\begin{cases}
\dfrac{C}{\sqrt{2}}\, (1 - 2x), & 0 \le x \le \phi, \\[2mm]
\dfrac{C}{2} - \dfrac{C}{\sqrt{2}}\, x, & \phi \le x \le 1 - \phi, \\[2mm]
0, & 1 - \phi \le x \le 1.
\end{cases}
\]
A direct check shows that $(u, z)$ is feasible for $\mathcal{P}_{A,B}$.
Indeed, for this $z$ the addition and deletion bounds both read $u(x) \ge \frac{C}{2} - \frac{C}{\sqrt{2}}\, x$, and the drift bound reads $u(x) \ge \frac{C}{\sqrt{2}}(1 - 2x)$.
We note that $\frac{C}{\sqrt{2}}(1 - 2x)$ is larger than or equal to $\frac{C}{2} - \frac{C}{\sqrt{2}}\, x$ exactly when $x \le \phi$. 
Additionally, $\frac{C}{2} - \frac{C}{\sqrt{2}}\, x$ is non-negative exactly when $x \le 1 - \phi$. 
Thus, by definition of $u$ and noting that $u(x)$ is the pointwise maximum of $\frac{C}{\sqrt{2}}(1 - 2x)$, $\frac{C}{2} - \frac{C}{\sqrt{2}}\, x$, and $0$, we obtain that the conditions on $u(x)$, $z(x)$, $A$, and $B$ in \Cref{lem:one-dimensional} are satisfied. 
Moreover,
\[
\int_0^1 u(x)\, dx = \frac{\sqrt{2} - 1}{2}\, C,
\]
which is exactly the right-hand side of \eqref{eq:one-dimensional}.
Thus, the conclusion of \Cref{lem:one-dimensional} is exact under its stated hypotheses.
\end{proof}

This does \emph{not} prove that $\sqrt{2} - 1$ is tight for either algorithm: the functions $u, z$ above have not been realized by a submodular instance.
\Cref{thm:positive_res,thm:neg_res} place the true worst-case factor of \SignSweep{} somewhere in the interval $[\sqrt{2} - 1, 0.4955]$; determining where in this interval it lies requires additional structure beyond the constraints in $\mathcal{P}_{A,B}$.

\section{Omitted Proofs for Hardness of Approximation}
\label{apx:sec:proofs_hardness}

In this section, we provide the missing proofs corresponding to \Cref{sec:hardness}. 
First, we prove \Cref{lem:blow_up_fcn}. 

\begin{proof}[Proof of \Cref{lem:blow_up_fcn}]
    Fix \(x\in[0,1]^{\groundset}\) and let \(S\subseteq \groundset\) be a random set containing each element \(a\in \groundset\) independently with probability \(x_a\). For every \(\ell\in \vertexset\), let \(S_\ell=S\cap \groundset_\ell\). Fix \(i,j\in \vertexset\) with \(i\neq j\). The total weight of directed edges from \(S_i\) to \(\groundset_j\setminus S_j\) is
\[
\frac{w_{i,j}|\vertexset|^2}{n^2}\cdot |S_i|\cdot
\left(\frac{n}{|\vertexset|}-|S_j|\right)
=w_{i,j}\cdot\frac{|S_i|}{|\groundset_i|}\cdot
\left(1-\frac{|S_j|}{|\groundset_j|}\right).
\]
Since \(S_i\) and \(S_j\) are independent and
\(\mathbb E[|S_\ell|/|\groundset_\ell|]=\operatorname{Pr}_G(x)_\ell\) for every \(\ell\in \vertexset\), taking expectations and summing over all \(i,j\in \vertexset\) yields
\[
g(x)=\mathbb E[g(S)]
=\sum_{i,j\in \vertexset}w_{i,j}\operatorname{Pr}_G(x)_i
\left(1-\operatorname{Pr}_G(x)_j\right),
\]
where we used that \(G\) has no self-loops.
\end{proof}

The rest of this section is dedicated to proving \Cref{lem:suff_mat_hiding_struct}. To construct an $(\eps, \delta)$-tight $(\partitmat, \projmat)$-mask for $F$, we follow the same ideas and techniques used in \cite{vondrak2013symmetry} (Section 3) to prove the existence of a pair of smoothing and decoy function for a submodular $f$ that is symmetric under a group of permutations. 
In particular, we first define $\Tilde{F}(x)$ as a linear combination of $F(x)$ and $H(x) \defeq F(\partitmat x)$, in the following way:
\begin{equation}
\label{eqn:Tilde_F}
    \Tilde{F}(x)  = (1-\phi(D(x))) F(x) + \phi(D(x)) H(x) \,,
\end{equation}
where $\phi$ is a ``smooth transition'' function \cite{vondrak2013symmetry} and $D(x) = \|\projmat x - x\|_2^2$. 
The function $\phi: \R_{\ge 0} \to [0, 1]$ is picked as in \cite{vondrak2013symmetry} so that it is equal to $1$ on a closed interval $[0, \delta]$, is smooth, and decays to $0$ very fast for $y \in [\delta, \infty)$.  
We then let $\Fhat(x) = \Tilde{F}(x) + \lambda J(x)$, where $J(x)$ is a nonnegative concave quadratic (in $x$) ``correction'' term, which ensures the non-positivity of the Hessian of $\Fhat$, and $\lambda = O(\frac{\eps \cdot \OPT}{\poly(n)})$. 

We now provide a few helper lemmas towards proving \Cref{lem:suff_mat_hiding_struct}. We begin with the following lemma that bounds, for the difference function $\fndiff(x) = F(x)-H(x)$, the absolute values of $\fndiff(x)$, the entries of $\fndiff$'s gradients, and the entries of the Hessians of $\fndiff$. 
Throughout the rest of the section, for a matrix $M \in \R^{m \times n}$, we define $\|M\|_{\mathrm{op}}$ as the operator norm of $M$ (i.e., $\|M\|_{\mathrm{op}} = \max_{x \in \R^n, \|x\|_2 = 1} \|M x\|_2$). 

\begin{lemma}[Gradient Agreement on a Subspace]
\label{lem:grad_agreement}
Let $f:2^{\groundset} \to \R_{\ge 0}$ be submodular, $\OPT = \max_{S \subseteq \groundset} f(S)$, $F$ be the multilinear extension of $f$, and $n = |\groundset|$. 
Let $\partitmat,\projmat \in\mathbb{R}^{n\times n}$ be 
doubly stochastic matrices satisfying that $\projmat$ is an orthogonal projection and $\partitmat \projmat=\projmat$. 
Define $D(x)=\|x-\projmat x\|_2^2$, $H(x)=F(\partitmat x),$ and $\fndiff(x)=F(x)-H(x)$ and set $K=\max_{u\in[0,1]^n}\|\nabla^2 \fndiff (u)\|_{\mathrm{op}}$.
Provided that $\nabla H(y)=\nabla F(y)$ for every $y \in \projmat([0,1]^n)$, then, for every $x\in[0,1]^n$ and $i,j\in[n]$,
\begin{enumerate}
    \item $|\partial_{ij}\fndiff(x)|\leq 8 \OPT, \enspace K\leq 8 n \OPT,$
    \item $\|\nabla \fndiff(x)\|_2\leq K \sqrt{D(x)}, \enspace |\fndiff(x)|\leq \frac K2 D(x)$
    \item $|\fndiff(x)|\leq 4 n \OPT D(x)$. 
\end{enumerate}
\end{lemma}

\begin{proof}
As in \cite{vondrak2013symmetry}, we write, for any $x \in [0, 1]^{\groundset}$, $\hat{x} \in \{0,1\}^{\groundset}$ to mean a random vector with $\Pr[\hat{x}_i] = x_i$ for all $i \in \groundset$ and every $\hat{x}_i$ is sampled independently.
As in \cite{vondrak2013symmetry}, we apply, for every $i, j \in \groundset$ with $i \ne j$, the identity 
\begin{align*}
\frac{\partial^2 F}{\partial x_i \partial x_j}
&= \mathbf{E}\bigl[f(\hat{x}) \mid \hat{x}_i = 1, \hat{x}_j = 1\bigr]
 - \mathbf{E}\bigl[f(\hat{x}) \mid \hat{x}_i = 1, \hat{x}_j = 0\bigr] \\
&- \mathbf{E}\bigl[f(\hat{x}) \mid \hat{x}_i = 0, \hat{x}_j = 1\bigr]
 + \mathbf{E}\bigl[f(\hat{x}) \mid \hat{x}_i = 0, \hat{x}_j = 0\bigr] \,.
\end{align*}
Thus, it immediately follows that $|\partial_{ij}F|\leq 4 \OPT$ for all $i \ne j$. Moreover, $\partial_{i,i}F = 0$ by multilinearity of $F$. 
Additionally, 
\[
\nabla^2 H(x)=\partitmat^\top\nabla^2F(\partitmat x)\partitmat.
\]
Using the non-negativity of entries of $\partitmat$ and the fact that $\partitmat$ is doubly-stochastic, we obtain 
$|\partial_{ij} H|\leq 4 \OPT$. 
Hence $|\partial_{ij} \fndiff|\leq 8 \OPT$, and
\[
\|\nabla^2 \fndiff\|_{\mathrm{op}}
\leq
\left(\sum_{i,j}|\partial_{ij} \fndiff|^2\right)^{1/2}
\leq 8 \OPT n \,.
\]
This proves item (1). 

Next, we prove items (2) and (3). 
Fix $x\in[0,1]^n$, denote $z=\projmat x$ and $d=x-z$.
Since $\partitmat \projmat=\projmat$,
\[
\fndiff(z)=F(z)-F(\partitmat z)=0\,.
\]
Additionally, $\nabla H(y)=\nabla F(y)$ for every $y \in \projmat([0,1]^n)$, we obtain $\nabla \fndiff(z)=0$.
Now, note that $z+td \in [0,1]^{\groundset}$ for every $0\leq t\leq 1$. 
Thus, 
\[
\nabla \fndiff(x)
=
\int_0^1\nabla^2 \fndiff(z+td)d\,dt,
\]
which implies
\[
\|\nabla \fndiff(x)\|_2\leq K\|d\|_2.
\]
Taylor's theorem, along with $\fndiff(z) = 0, \nabla \fndiff(z) = \veczero$, also gives
\[
\fndiff(x)
= 
\int_0^1(1-t)\,
d^\top\nabla^2 \fndiff(z+td)d\,dt.
\]
Consequently,
\[
|\fndiff(x)|\leq \frac K2\|d\|_2^2 \,,
\]
which proves item (2). Using the bound on $K$ we obtained above, item (3) follows as well. 
\end{proof}

Next, the following lemma in \cite{vondrak2013symmetry} helps us bound the first- and second-order derivatives of the squared difference function $\|x-\projmat x\|_2^2$. 

\begin{lemma}[Lemma 3.6 in \cite{vondrak2013symmetry}]
\label{lem:grad_at_diff}
    Let $\projmat \in \R_{\ge 0}^{n \times n}$ be a doubly stochastic, orthogonal projection matrix. 
    For the function $D:[0, 1]^n \to \R$ defined as $D(x)=\|x-\projmat x\|_2^2$, we have 
    \begin{enumerate}
        \item $\nabla D(x) = 2 (x - \projmat x)$, and therefore $\|\nabla D\| = 2 \sqrt{D(x)}$
        \item For all $i, j \in [n]$, $|\frac{\partial^2 D}{\partial x_i \partial x_j}| \le 2$. 
    \end{enumerate}
\end{lemma}

\begin{proof}
Write $\bar{x}=Px$ and let $\delta_{ij} = 1$ if $i = j$ and $0$ otherwise. 
Since
\[
D(x)=\sum_{i=1}^n (x_i-\bar{x}_i)^2,
\]
differentiating with respect to $x_j$ gives
\begin{align*}
\frac{\partial D}{\partial x_j}(x)
&=2\sum_{i=1}^n (x_i-\bar{x}_i)
   \bigl(\delta_{ij}-P_{ij}\bigr)\\
&=2(x_j-\bar{x}_j)
   -2\bigl[P^\top(x-\bar{x})\bigr]_j.
\end{align*}
Because $P$ is an orthogonal projection, $P^\top=P$ and $P^2=P$.
Thus $P^\top(x-\bar{x})=Px-P^2x=0$, so
\[
\nabla D(x)=2(x-Px)
\qquad\text{and}\qquad
\|\nabla D(x)\|_2^2
=4\sum_{j=1}^n(x_j-\bar{x}_j)^2
=4D(x).
\]

Differentiating once more yields
\[
\frac{\partial^2 D}{\partial x_i\,\partial x_j}(x)
=2\frac{\partial}{\partial x_i}(x_j-\bar{x}_j)
=2(\delta_{ij}-P_{ji}).
\]
Both $\delta_{ij}$ and $P_{ji}$ lie in $[0,1]$, since $P$ is
doubly stochastic. Hence
$\left|\frac{\partial^2 D}{\partial x_i\,\partial x_j}(x)\right|
\le 2$ for all $i,j\in[n]$.
\end{proof}

The next lemma in \cite{vondrak2013symmetry} states that there exists a suitable  ``smooth transition function'' $\phi$ (see \eqref{eqn:Tilde_F}) that satisfies the properties mentioned earlier in this section. 

\begin{lemma}[Lemma 3.7 in \cite{vondrak2013symmetry}]
\label{lem:cutoff}
For any $\alpha,\beta>0$, there exist $\delta\in(0,\beta)$
and $\phi:[0,\infty)\to[0,1]$ with absolutely continuous
first derivative such that:
\begin{enumerate}
    \item $\phi(t)=1$ for $0\leq t\leq\delta$;
    \item $\phi(t)<e^{-1/\alpha}$ for $t\geq\beta$;
    \item $|t\phi'(t)|\leq 4\alpha$ for every $t\geq0$;
    \item $|t^2\phi''(t)|\leq 10\alpha$ almost surely on
    $t\geq0$.
\end{enumerate}
\end{lemma}

Next, we provide a lemma adapted from Lemma 3.8 in \cite{vondrak2013symmetry} that helps us bound the first- and second-order derivatives of the function $\Tilde{F}$ defined earlier in this section. These bounds ensure that we can add a correction term to $\Tilde{F}$ that is small enough, in absolute value, at every $x \in [0,1]^{\groundset}$.

\begin{lemma}
\label{lem:smoothing-derivatives}
Let $f:2^{\groundset} \to \R_{\ge 0}$ be submodular, $\OPT = \max_{S \subseteq \groundset} f(S)$, $F$ be the multilinear extension of $f$, 
and $\projmat, \partitmat \in \R_{\ge 0}^{\groundset \times \groundset}$ be doubly stochastic, orthogonal projection matrices, so that $\partitmat \projmat = \projmat$. 
Suppose that $\partitmat^\top \nabla F(x) = \nabla F(x)$ for all $x \in \projmat([0,1]^{\groundset})$. 
Define $H(x) = F(\partitmat x)$ and $D(x) = \|x - \projmat x\|_2^2$. 
Fix $\alpha,\beta>0$, pick $\phi$ as in
Lemma~\ref{lem:cutoff} for values $\alpha, \beta$, and set $\widetilde F(x) = (1-\phi(D(x))) F(x) + \phi(D(x))H(x)$. 
Then, for every $i,j\in X$ and almost every $x\in[0,1]^X$, 
\[
\frac{\partial^2\widetilde F}
     {\partial x_i\partial x_j}(x)
\leq 512 \OPT |X|\alpha.
\]
If, in addition, $\frac{\partial F}{\partial x_i}(x) \geq 0 \enspace \text{for all } i\in X \text{ and } x\in[0,1]^X,$ then 
\[
\frac{\partial\widetilde F}{\partial x_i}(x)
\geq-64 \OPT |X|\alpha \,.
\] 
\end{lemma}

The proof of \Cref{lem:smoothing-derivatives} closely follows the steps of the proof of Lemma 3.8 in \cite{vondrak2013symmetry}. 
To prove \Cref{lem:smoothing-derivatives}, we first provide the following lemma regarding doubly stochastic matrices. 

\begin{lemma}
\label{lem:doubly_st_prop}
    Let $\groundset$ be a set of $n$ elements and $\partitmat \in \R_{\ge 0}^{\groundset \times \groundset}$ be a doubly stochastic matrix. For every $u \in \R^{\groundset}$, $\|\partitmat u\|_2 \le \|u\|_2$.  
    Additionally, for every $u \in \R^{\groundset}$, $\partitmat u = u$ if and only if $\partitmat^\top u = u$. 
\end{lemma}

\begin{proof}
    Since $M$ is doubly stochastic, Jensen's inequality gives
\[
\|Mu\|_2^2
=\sum_i\left(\sum_j M_{ij}u_j\right)^2
\le \sum_{i,j} M_{ij}u_j^2
=\|u\|_2^2.
\]
Note that the same argument for $\partitmat^{\top}$ implies $\|\partitmat^\top u\|_2 \le \|u\|_2$. 

    Next, let $z \in \R^{\groundset}$ so that $\partitmat z = z$. We have  
    \[
    \|M^\top z-z\|_2^2
    =\|M^\top z\|_2^2-2\langle z,Mz\rangle+\|z\|_2^2
    \le 0.
    \]
    where the last inequality follows from the fact that $\|\partitmat^\top u\|_2 \le \|u\|_2$. 
    Thus, we obtain $\|M^\top z-z\|_2^2 = 0$, so $M^\top z = z$. The same argument applied when starting from $z$ with $\partitmat^\top z = z$ implies that $\{z \mid \partitmat z = z\} = \{z \mid \partitmat^\top z = z\}$. 
\end{proof}

\begin{proof}[Proof of \Cref{lem:smoothing-derivatives}]
Let $n=|X|$ and $\fndiff=F-H$, so that for all $x \in [0, 1]^{\groundset}$
\[
\widetilde F(x)=F(x)-\phi(D(x))\fndiff(x) \,.
\]
For simplicity, for any function $\zeta$, we write $\partial_i \zeta(x)$ to mean $\frac{\partial \zeta(x)}{\partial x_i}$ and $\partial_{i, j} \zeta(x)$ to mean $\frac{\partial^2 \zeta}{\partial x_i \partial x_j}(x)$.

We first verify the gradient condition $\nabla H(z)=\nabla F(z)$ for all $z \in P([0,1]^X)$ needed in \Cref{lem:grad_agreement}. 
Since $\partitmat$ is doubly stochastic, by \Cref{lem:doubly_st_prop}, $\|\partitmat u\|_2 \le \|u\|_2$. 
The same inequality holds for $M^\top$. 
The identity $MP=P$ gives $Mz=z$ for every $z\in \projmat([0,1]^{\groundset})$, which, by \Cref{lem:doubly_st_prop}, implies $M^\top z=z$ for every $z \in\projmat([0,1]^{\groundset})$. 
For $z \in P([0,1]^X)$, we have $Mz=z$ and, by hypothesis,
$\partitmat^\top \nabla F(z) = \nabla F(z)$. Consequently, for every $z \in P([0,1]^X)$, 
\[
H(z)=F(z)
\qquad\text{and}\qquad
\nabla H(z)=M^\top\nabla F(Mz)=\nabla F(z) \,,
\]
which proves the gradient condition required by \Cref{lem:grad_agreement}. 

Next, as in the proof of \Cref{lem:grad_agreement}, we note that $|\partial_{i,j}F(x)|\leq 4 \OPT$ for all $i, j \in \groundset$. 
The identity
\[
\nabla^2 H(x)=M^\top\nabla^2F(Mx)M
\]
gives the same entrywise bound for $\nabla^2 H$, using the
nonnegativity and unit column sums of $M$. Hence
$\|\nabla^2 \fndiff(x)\|_{\mathrm{op}}\le 8\,\mathrm{OPT}\,n$.
Since $\fndiff$ and $\nabla \fndiff$ vanish at $Px$, the Taylor estimates in
\Cref{lem:grad_agreement} give
\begin{equation}
\label{ineq:diff_fn_bounds}
    |\fndiff(x)|\le 8\,\mathrm{OPT}\,n D(x)
\qquad\text{and}\qquad
|\partial_i \fndiff(x)|\le 8\,\mathrm{OPT}\,n\sqrt{D(x)} \,.
\end{equation}

By \Cref{lem:grad_at_diff},
\[
|\partial_i D(x)|\le 2\sqrt{D(x)} 
\qquad\text{and}\qquad
|\partial_{i,j} D(x)|\le 2.
\]
We also have $|\partial_i D(x)|=2|x_i-(Px)_i|\le 2$, since $x$ and
$Px$ both lie in $[0,1]^X$.

Differentiating $\widetilde F(x) = (1-\phi(D(x))) F(x) + \phi(D(x))H(x)$ once gives
\[
\partial_i\widetilde F(x)
=\partial_i F(x) -\phi(D(x))\partial_i \fndiff(x)
-\phi'(D(x))(\partial_i D(x)) \fndiff(x).
\]
Using \eqref{ineq:diff_fn_bounds}, $|\partial_i D(x)|\le 2$ and \Cref{lem:cutoff}, we obtain
\begin{equation}
\label{ineq:F_tilde_bound1}
    \left|
\partial_i \widetilde F(x)
-\bigl(\partial_i F(x)-\phi(D(x))\partial_i \fndiff(x)\bigr)
\right|
\le 16\,\mathrm{OPT}\,n\,|D(x) \phi'(D(x))|
\le 64\,\mathrm{OPT}\,n\alpha \,.
\end{equation}
If $\nabla F(x)$ is entrywise nonnegative throughout the cube, then
$\nabla H(x)=M^\top\nabla F(Mx)$ is also entrywise nonnegative.
In that case,
\[
\partial_i F(x)-\phi(D(x))\partial_i \fndiff(x)
=(1-\phi(D(x)))\partial_i F(x)+\phi(D(x))\partial_i H(x)\ge 0,
\]
and, by \eqref{ineq:F_tilde_bound1}, we obtain $\partial_i \widetilde F(x) \ge -64\,\mathrm{OPT}\,n\alpha$, as desired. 

To prove $\partial_{i, j} \widetilde F(x) \leq 512 \OPT |X|\alpha$, 
note that by definition of $\phi$, we have that there exists $\delta \in (0, \beta)$ so that $\phi(D(x)) = 1$ whenever $D(x) \le \delta$. 
Since \(\nabla D(x)=2(x-Px)\neq0\) whenever \(D(x)>0\), the inverse function theorem and Fubini's theorem imply that the preimage of any measure zero subset of \((0,\infty)\) under \(D\) has measure zero. 
Additionally, by item (1) of \Cref{lem:cutoff} $\phi(D(x))$ is constant in a neighborhood around any point $y$ with $D(y) = 0$. 
Hence, differentiating $\widetilde F(x) = (1-\phi(D(x))) F(x) + \phi(D(x))H(x)$ a second time gives
\begin{align*}
\partial_{ij}\widetilde F(x)
={}&\partial_{ij}F(x)-\phi(D(x))\partial_{ij} \fndiff(x)\\
&-\phi''(D(x))(\partial_i D(x))(\partial_j D(x)) \fndiff(x)\\
&-\phi'(D(x)) \bigl(
  (\partial_j D(x))(\partial_i \fndiff(x))
  +(\partial_{ij} D(x)) \fndiff(x)
  +(\partial_i D(x))(\partial_j \fndiff(x))
\bigr).
\end{align*}
Using \eqref{ineq:diff_fn_bounds}, \Cref{lem:grad_at_diff} and item (4) of \Cref{lem:cutoff} along the arguments about the preimage of $D$ at \(D(x)>0\) and that $\phi \circ D$ is constant near \(D(x)=0\), 
the term involving $\phi''$ is bounded in absolute value by
$32 n \,\mathrm{OPT}\,\,|D(x)^2 \phi''(D(x))|$ and 
each of the three terms
involving $\phi'(D(x))$ is bounded in absolute value by
$16 n \,\mathrm{OPT}\,\,|D(x)\phi'(D(x))|$. Hence, by \Cref{lem:cutoff}, we obtain 
\begin{align*}
\left|
\partial_{ij}\widetilde F(x)
-\bigl(\partial_{ij} F(x)-\phi(D(x))\partial_{ij} \fndiff(x)\bigr)
\right|
&\le 32\,\mathrm{OPT}\,n\,|D(x)^2\phi''(D(x))|
   +48\,\mathrm{OPT}\,n\,|D(x)\phi'(D(x))|\\
&\le (320+192)\,\mathrm{OPT}\,n\alpha\\
&=512\,\mathrm{OPT}\,n\alpha.
\end{align*}

Since $f$ is submodular, $\nabla^2 F(x)$ is entrywise nonpositive
throughout the cube. The Hessian formula for $H$ and the
nonnegativity of $M$ give the same sign for $\nabla^2 H(x)$. Thus
\[
\partial_{ij}F(x)-\phi(D(x))\partial_{ij} \fndiff(x)
=(1-\phi(D(x)))\partial_{ij}F(x)+\phi(D(x))\partial_{ij} H(x)\le 0 \,.
\]
It follows that $\partial_{ij}\widetilde F(x)\le
512\,\mathrm{OPT}\,|X|\alpha$ almost everywhere, as claimed.
\end{proof}

Finally, we prove \Cref{lem:suff_mat_hiding_struct}. 

\begin{proof}[Proof of \Cref{lem:suff_mat_hiding_struct}]
    Let $n=|X|$ and fix $\eps>0$. 
    If $\mathrm{OPT}=0$, then
$f\equiv 0$ by nonnegativity, so $\widehat F=\widehat H=0$
is a mask for any $\delta>0$. Hence, we may assume without loss of generality that $\mathrm{OPT}>0$. 
Pick \[
\beta=\frac{\eps}{16n},
\qquad
\alpha=\frac{\eps}{2000n^3}.
\]
Let \(\phi\) and \(r\in(0,\beta)\) be the function and threshold (i.e., the threshold for which items (1)-(4) of \Cref{lem:cutoff} hold) given by \Cref{lem:cutoff} for \(\alpha,\beta\), and set \(\delta=\sqrt r\).

Now, define $H(x)=F(\partitmat x)$, $D(x)=\|x- \projmat x\|_2^2$, and 
\[
\widetilde F(x)
=(1-\phi(D(x)))F(x)+\phi(D(x)) H(x) \,.
\]
Additionally, let \[
J(x)=n^2+3n\sum_{i\in X}x_i
       -\left(\sum_{i\in X}x_i\right)^2,
\qquad
\lambda=256\,\mathrm{OPT}\,n\alpha.
\]
On the cube, $0\le J(x)\le 3n^2$, and $\partial_{ij}J(x)=-2$
for every $i,j\in X$. Since $M$ preserves the sum of the
coordinates, $J(Mx)=J(x)$. 
Moreover, let 
\[\widehat F(x) \defeq \widetilde F(x) + \lambda J(x),
\qquad
\widehat H(x)=\widehat F(\partitmat x) \,.
\]

Having defined $\widehat H$ and $\widehat F$, we now show that $(\Fhat, \decoy)$ is an $(\eps, \delta)$-tight $(\partitmat, \projmat)$-mask for $F$. 
First, note that 
both functions are nonnegative on $[0,1]^{\groundset}$ and that item (1) of \Cref{def:hiding_struct} is trivially satisfied by definition. 
By the assumption in our lemma statement, 
$\partitmat^\top \nabla F(x) = \nabla F(x)$ for all $x \in \projmat([0, 1]^{\groundset})$. 
Hence, the conditions in \Cref{lem:grad_agreement,lem:smoothing-derivatives} are satisfied. 
If $D(x)\le\beta$, the estimate from \Cref{lem:grad_agreement} on $|F(x) - H(x)|$ gives
$|\widetilde F(x)-F(x)|\le\eps\,\mathrm{OPT}/2$.
If $D(x)\ge\beta$, then 
\[
|\widetilde F(x) - F(x)| \le e^{-1/\alpha} |H(x) - F(x)| \le e^{-1/\alpha} 8 n \OPT \le \eps \OPT / 2\,,
\]
by item (2) of \Cref{lem:cutoff}. Hence for every $x\in[0,1]^X$, 
\[
|\widehat F(x)-F(x)|
\le \frac{\eps\,\mathrm{OPT}}{2}
    +768\,\mathrm{OPT}\,n^3\alpha
\le \eps\,\mathrm{OPT} \,,
\]
which implies item (2) of \Cref{def:hiding_struct}.

Next, note that whenever \(\|x-Px\|_2\le\delta\), we have \(D(x)\le\delta^2=r\), and hence \(\phi(D(x))=1\) by item (1) of \Cref{lem:cutoff}, which implies 
\[
\widehat H(x)
=H(\partitmat x)+\lambda J(\partitmat x)
=H(x)+\lambda J(x)
=\widehat F(x) \,,
\]
where for the last equality we used that $\partitmat$ is an orthogonal projection matrix. 
Thus, item (3) of \Cref{def:hiding_struct} follows. 

Finally, since $\phi$ is constant on $[0,r]$, Lemma~B.3(4) gives
$|\phi''(t)|\le 10\alpha/r^2$ for almost every $t\ge0$.
Absolute continuity of $\phi'$ therefore makes $\phi'$ Lipschitz.
As $F,H,D,J$ are polynomials, the product and chain rules on the compact
cube show that $\widehat F$ has Lipschitz first partial derivatives.
\Cref{lem:smoothing-derivatives}
gives $\partial_{ij}\widetilde F(x) \le512\,\mathrm{OPT}\,n\alpha$
almost surely on the cube. Thus
\[
\partial_{ij}\widehat F(x)
\le 512\,\mathrm{OPT}\,n\alpha-2\lambda=0.
\]
almost surely on the cube. 
Now, since \(\widehat H(x)=F(Mx)+\lambda J(x)\), we have
\[
\nabla^2\widehat H(x)
=M^\top\nabla^2F(Mx)M-2\lambda\mathbf1\mathbf1^\top,
\]
which is entrywise nonpositive by submodularity of \(f\) and nonnegativity of \(M\).
Moreover, \(\widehat H\) is a polynomial and hence has Lipschitz first partial derivatives on the cube. This establishes item (4) of Definition 4.3. Therefore, \((\widehat F,\widehat H)\) is an \((\varepsilon,\delta)\)-tight \((M,P)\)-mask for \(F\).
\end{proof}

\end{document}